\documentclass[preprint,epsfig,showkeys,amsmath,amssymb,aps,physrev,floatfix,nofootinbib,11pt]{revtex4}
\usepackage{graphicx}
\usepackage{dcolumn}
\usepackage{bm}
\usepackage{amsfonts,amsmath,hyperref,url, color}
\hypersetup{
colorlinks=true,
citecolor=black,
linkcolor=black,
urlcolor=black
}
\usepackage{bm, bbm}
\usepackage{graphicx}
\usepackage{mathtools}
\usepackage{nccmath}
\usepackage[font=small,labelfont=bf]{caption}
\usepackage{tabularx}

\usepackage[utf8]{inputenc}
\usepackage[english]{babel}
\usepackage{amsmath,amsfonts,amssymb}
\usepackage{hyperref}
\usepackage{caption,adjustbox}
\usepackage{multirow}
\usepackage{cleveref}
\usepackage{fontawesome}
\usepackage{comment}
\usepackage{graphicx}
\usepackage{float}
\usepackage{bbding}
\usepackage[usenames,dvipsnames]{xcolor}
\usepackage[arrowdel]{physics}
\usepackage{tensor}
\usepackage{cancel}
\usepackage{tikz}
\usepackage{cleveref}
\usepackage{mathrsfs}
\usepackage{listings} 
\usepackage[title,toc,titletoc]{appendix}
\usepackage{titlesec}
\usepackage{tocloft}
\usetikzlibrary{decorations.pathmorphing, patterns,shapes, decorations.pathreplacing}

	\usepackage{amstext,amsthm,verbatim,cancel,epsfig} 
\usepackage{color}

\newcommand{\be}{\begin{equation}}
\newcommand{\ben}{\begin{equation*}}
\newcommand{\ee}{\end{equation}}
\newcommand{\een}{\end{equation*}}
\newcommand{\ba}{\begin{eqnarray}}
\newcommand{\ea}{\end{eqnarray}}

\newcommand{\bal}{\begin{align}}
\newcommand{\eal}{\end{align}}

\newcommand{\bea}{\begin{eqnarray}}
\newcommand{\eea}{\end{eqnarray}}
\newcommand{\bit}{\begin{itemize}}
\newcommand{\eit}{\end{itemize}}

\graphicspath{ {./images} }

\begin{document}

%\title{Noncommutative deformations of quantum evolution and neutrino oscillations}

\title{Quantum spacetime signatures in neutrino oscillation phases}

\author{Michele Arzano}
\email{michele.arzano@unina.it}
\affiliation{Dipartimento di Fisica ``E. Pancini", Universit\`a di Napoli Federico II, I-80125 Napoli, Italy\\INFN, Sezione di Napoli, Complesso Universitario di Monte S. Angelo,
Via Cintia Edificio 6, 80126 Napoli, Italy}

\author{Miriam Cozzolino}
\email{miria.cozzolino@studenti.unina.it}

\affiliation{Dipartimento di Fisica ``E. Pancini", Universit\`a di Napoli Federico II, I-80125 Napoli, Italy}

\author{Antonio Del Prete}
\email{antonio.delprete@ncbj.gov.pl}
\affiliation{National Centre for Nuclear Research, Pasteura 7, 02-093 Warsaw, Poland}

\author{Paolo Palumbo}
\email{paolo.palumbo@unina.it}
\affiliation{Dipartimento di Fisica ``E. Pancini", Universit\`a di Napoli Federico II, I-80125 Napoli, Italy\\  INFN, Sezione di Napoli, Complesso Universitario di Monte S. Angelo,
Via Cintia Edificio 6, 80126 Napoli, Italy}

\author{Marco Refuto}
\email{marco.refuto@unina.it}

\affiliation{Dipartimento di Fisica ``E. Pancini", Universit\`a di Napoli Federico II, I-80125 Napoli, Italy\\ INFN, Sezione di Napoli, Complesso Universitario di Monte S. Angelo,
Via Cintia Edificio 6, 80126 Napoli, Italy}

\begin{abstract}
We derive a coherent shift of the neutrino oscillation phase arising from noncommutative deformations of spacetime symmetries. We focus on the $\kappa$-Poincaré algebra, and show how
the effect arises from a modified action of time and space translations on the neutrino density matrix in which the evolution remains unitary. The phase shift induces distinctive phenomenological signatures, including a breaking of the standard $L/E$ scaling, an apparent energy dependence of the inferred neutrino mass-squared difference and a calculable displacement of the oscillation nodes. We use the KamLAND reactor data to estimate the sensitivity to the deformation scale $E_{\rm QG}$ and discuss the prospects for a complementary test with solar-neutrino data from Super-Kamiokande IV.

\end{abstract}


\maketitle

\section{Introduction}
A wide range of quantum gravity frameworks 
feature a breakdown of the classical description of spacetime as a smooth manifold as the Planck scale is approached. This possibility raises a central question: can these departures from the conventional description of spacetime give rise to experimentally observable effects? Noncommutative models of spacetime provide concrete settings in which this question can be investigated \cite{Snyder:1946qz, Doplicher:1994tu}. Although direct experimental access to Planck scale energies remains unavailable, small corrections may, in suitable circumstances, accumulate over long propagation distances or affect observables accessible to precision measurements. These possibilities have motivated a broad programme of quantum gravity phenomenology, seeking experimentally distinguishable consequences of microscopic spacetime structure \cite{Addazi:2021xuf}.

Neutrino oscillations provide an interesting setting for these investigations, since flavour conversion probes quantum interference between different mass components of a neutrino state. In vacuum, their relative propagation phases are controlled by the mass-squared differences and the ratio of propagation distance to neutrino energy. Small corrections to these phases can therefore modify the oscillation pattern even when their effects on individual-particle propagation are difficult to resolve directly. This offers a complementary approach to searches based on particle arrival times \cite{Amelino-Camelia:2008aez, Addazi:2021xuf, Amelino-Camelia:2025lqn, Christian:2004xb}.

The use of neutrino oscillations to investigate departures from conventional spacetime physics has a substantial history. Quantum-gravity-inspired modifications of propagation and more general violations of Lorentz symmetry have been studied as sources of non-standard oscillation phases and energy dependences \cite{Brustein:2001ik,Kostelecky:2003cr, Sprenger:2010dg}. Alternative approaches involve modifying the dynamics, either by defining a deformed Dirac equation in quantum spacetime \cite{Camargo:2026zuo} or by absorbing spacetime non-commutativity into a momentum-dependent redefinition of coordinates when writing the action \cite{Sreekumar:2026glw}. A separate line of investigation has considered possible losses of quantum coherence, described through modifications of density-matrix evolution \cite{Lisi:2000zt}. All methods ultimately lead to modified formulas for neutrino oscillations.

Deformed relativistic symmetries offer a framework in which a microscopic length or energy scale can enter without necessarily introducing a preferred class of inertial observers \cite{Amelino-Camelia:2000stu}. A prominent example is the $\kappa$-Poincaré Hopf algebra associated with $\kappa$-Minkowski noncommutative spacetime \cite{Lukierski:1992dt, Majid:1994cy, Arzano:2021scz}. In the so-called {\it classical basis}, the commutation relations and the single-particle Casimir retain their ordinary Poincaré form, while the deformation resides in the coproducts and antipodes \cite{Borowiec:2009vb, Kovacevic:2012an}. These maps determine how symmetry generators act on tensor products and dual representations, and consequently enter their action on density operators. The standard form of a single-particle mass shell therefore does not, by itself, exhaust the possible consequences of the deformation for quantum interference.

An early proposal by one of the authors suggested that the deformed action of the time-translation generator could lead to a Lindblad-like evolution equation, connecting deformed spacetime symmetries with fundamental decoherence \cite{Arzano:2014cya}. This possibility was developed further in \cite{Arzano:2022nlo}, and its potential consequences for neutrino oscillations were investigated in \cite{DEsposito:2023psn}. Recently, the physical consistency of the deformed action on density operators has been reassessed in \cite{Arzano:2026gng}. The work critically examined evolution prescriptions constructed from deformed adjoint actions and identified, within the framework considered, an admissible evolution governed by a Hermitian effective Hamiltonian. In the $\kappa$-deformed case, this evolution {\it preserves purity while modifying the generator of time translations}.

This result shifts the focus of the phenomenological question to: does the deformed effective Hamiltonian affect coherent interference when all other single particle structures are left undeformed? In this work, we explore this question in the context of neutrino flavour oscillations. Working in a two-flavour vacuum framework and at leading order in the inverse deformation scale $E_{QG}$, we derive the transition probability and examine its wave-packet description. In the ultrarelativistic regime, our principal result takes the form

\begin{equation}
    \mathcal{P}(\beta\to\alpha, L, E) = \sin^2(2\theta) \sin^2\left[\frac{\Delta m^2}{4\hbar c} \left( 1 + \frac{1}{2} \frac{E}{E_{\rm QG}} \right) \frac L E \right],
\end{equation}
The correction introduces an additional contribution to the oscillation phase that is independent of neutrino energy at fixed baseline length. Consequently, the probability no longer depends on $L/E$ alone, and the locations of the oscillation nodes are shifted. We investigate these signatures and use reactor and solar neutrino measurements to obtain preliminary constraints on the scale of the deformation.

The paper is organized as follows. In Sec. II, we examine the deformed generators of the $\kappa$-Poincaré algebra and their algebraic features. Sec. III is dedicated to the analytical derivation of the deformed neutrino transition probability. In Sec. IV, we study the impact of the result on the oscillations, studying possible regimes, how the oscillations are deformed and where the deformation is maximized. In Sec. V we test our model against experimental datasets from reactor and solar sources to constrain the quantum gravity scale $E_{\rm QG}$. Finally, Sec. VI presents our conclusions and future outlook. 

Throughout section III, we will adopt natural units $\hbar=c=1$. 

\section{Deformed symmetries: the $\kappa$-Poincar\'e algebra}\label{a}

Our analysis will focus on the so-called classical basis of the $\kappa$-Poincaré algebra \cite{Lukierski:1992dt,Majid:1994cy,Arzano:2021scz,Borowiec:2009vb, Kovacevic:2012an}. As anticipated in the Introduction, the $\kappa$-Poincaré algebra describes  symmetry transformations compatible with the coordinate algebra of the $\kappa$-Minkowski noncommutative spacetime
\begin{equation}
    [\hat{x}^{0},\hat{x}^{i}]=i\ell\hat{x}^{i},
\qquad
[\hat{x}^{i},\hat{x}^{j}]=0.
\end{equation}
We shall focus here on the $1+1$ dimensional case, since this setting will be the relevant one for the study of neutrino oscillations in which one restricts the attention to collinear propagation along the source–detector axis. The distinctive feature of the classical basis lies in its algebraic structure, since the commutation relations of the generators and the mass Casimir operator $C$ remain undeformed: 
\begin{equation}\label{poinc1+1}
    \begin{split}
        [P_0,P]=0, \quad [N,P_0]=iP, \quad [N,P]=iP_0,
    \end{split}
\end{equation}

\begin{equation}
    C = P_0^2 - P^2,
\end{equation}
where $P_0$ and $P$ are, respectively, the generators of time and spatial translations and $N$ is the generator of boosts.

The effects of the deformation are restricted to the non-trivial structure of the coalgebra sector, which governs how symmetries act on composite systems and operators. Specifically, this is encoded in the coproduct and antipode maps of the generators, denoted, respectively by $\Delta$ and $S$, which are mathematical structures that generalize the standard Leibniz rule and the notion of inverse transformations (see \cite{Arzano:2021scz} for more details). Within this setting, these deformed maps assume the following form at leading order in $\ell$:

\begin{equation}\label{originalstrucutre}
    \begin{split}
    \Delta P_0 &= P_0 \otimes \mathbbm{1} + \mathbbm{1} \otimes P_0 + \ell \,P \otimes P + o\left(\ell\right),\\
    \Delta P &= P \otimes \mathbbm{1} + \mathbbm{1}\otimes P + \ell \,P \otimes P_0 + o\left(\ell\right),\\
    \Delta N&= N \otimes \mathbbm{1} + \mathbbm{1} \otimes N - \ell P_0 \otimes N + o \left( \ell \right),\\
    S(P_0) &= -P_0 + \ell \, P^2 + o\left(\ell\right),\\
    S(P) &= -P + \ell\,  P P_0 + o\left(\ell \right),\\
    S(N)&= -N - \ell P_0 N+o\left(\ell\right).
    \end{split}
\end{equation}
The coproduct $\Delta$ dictates how generators act on tensor products while the antipode $S$ governs the action on dual (bra) states from the left, so that the pairing $\langle\phi|\psi\rangle$ stays invariant. In the undeformed case these maps are {\it primitive}, i.e. of the form 
\begin{equation}
    \Delta X = X\otimes\mathbbm{1}+\mathbbm{1}\otimes\, X\qquad S(X)=-X
\end{equation}
and combine to give the familiar adjoint action on any operator. Let us consider for example the projector $\rho_\psi=|\psi\rangle\langle\psi|$: using the coproduct for the ket-bra product and the antipode for the bra,
\begin{equation}
X(\rho_\psi) = X|\psi\rangle\langle\psi| + |\psi\rangle X^*(\langle\psi|) =  X|\psi\rangle\langle\psi| + |\psi\rangle \langle\psi| S(X) =[X,\rho_\psi]\,.
\end{equation}
By linearity, using the spectral decomposition of self-adjoint operators, we thus see that coproduct and antipode encode the usual adjoint action by commutator on a generic observable. Using Sweedler's notation for the coproduct $\Delta X = X_{(1)}\otimes X_{(2)}$, we can write the action of a generator on $\rho_\psi$ as 
\begin{equation}
    X(\rho_\psi)=X_{(1)}\,\rho_\psi\, S(X_{(2)}) = \mathrm{ad}_X(\rho).
\end{equation} 
More generally one can define left and right adjoint actions 
\begin{equation}\label{adjLR}
    \begin{split}
    &\mathrm{ad}^L_X(\rho)= X_{(1)}\rho S(X_{(2)}),\\
    &\mathrm{ad}^R_X(\rho) = S(X_{(1)})\rho X_{(2)},
    \end{split}
\end{equation}
which in the undeformed case give $\mathrm{ad}^L_X(\rho) = [X, \rho]$ and $\mathrm{ad}^R_X(\rho) = -[X, \rho]$. For a non-trivial Hopf algebra in which co-products and antipodes are not primitive (like in the case of the translation sector of the $\kappa$-Poincaré algebra \eqref{originalstrucutre}), these adjoint actions do not reduce to a standard commutator and, in general are not connected by the relation $\mathrm{ad}^L_X(\rho)=- \mathrm{ad}^R_X(\rho)$.

As shown in Ref.~\cite{Arzano:2026gng}, an evolution built from the left adjoint action and its Hermitian conjugate can fail to preserve the positivity of the density matrix. This motivates considering linear combinations of both adjoint actions and their Hermitian conjugates. In the models analyzed there, requiring the usual von Neumann equation in the undeformed limit and cancelling the terms that spoil positivity selects a particular combination.
In particular, for the evolution of a density matrix $\rho$ generated by a Hamiltonian $H$ the prescription derived in Ref. \cite{Arzano:2026gng} gives

\begin{equation}
    i\partial_t \rho = \frac{1}{4} \left( \mathrm{ad}^L_H(\rho)-[\mathrm{ad}^L_H(\rho)]^\dagger-\mathrm{ad}^R_H(\rho)+[\mathrm{ad}^R_H(\rho)]^\dagger \right).
    \label{Deformed evolution}
\end{equation}
From \eqref{adjLR} we have the following adjoint actions for the time translation generator $P_0$
\begin{equation}
\begin{split}
\operatorname{ad}^{L}_{P_0}(\rho)
&=[P_0,\rho]
+\ell\bigl(\rho P^2-P\rho P\bigr)
+\mathcal{O}(\ell),\\
\operatorname{ad}^{R}_{P_0}(\rho)
&=-[P_0,\rho]
+\ell\bigl(P^2\rho-P\rho P\bigr)
+\mathcal{O}(\ell),
\end{split}
\end{equation}
and the resulting evolution of the density matrix is governed by a {\it standard} Liouville-von Neumann equation
\begin{equation}\label{deformedhamiltonianevol}
    \partial_t\rho=-i[H^{\mathrm{eff}},\rho],  
\end{equation}
where the effective Hamiltonian operator is given by

\begin{equation}\label{deformedhamiltoniankgalilei}
    H^{\mathrm{eff}} = P_0 - \frac{\ell}{2}P^2.
\end{equation}
We can also find the infinitesimal transformation of the quantum state under the $P$ and $N$ generators, obtaining, respectively,
\begin{equation}\label{Pdeformed}
    i \partial_x \rho = [P, \rho] + \frac{\ell}{4} \left( \rho \{P_0, P\} - \{P_0, P\} \rho \right) + o(\ell)=[P^{\mathrm{eff}},\rho],
\end{equation}
with 
\begin{equation}\label{Pdeformed2}
    P^{\mathrm{eff}} = P - \frac{\ell}{4} \{P_0, P\} = P-\frac{\ell}{2}P_0 P,
\end{equation}
and

\begin{equation}
    i\partial_\eta \rho = [N,\rho] + \frac{\ell}{4} [\{ N, P_0 \},\rho] = [N^{\mathrm{eff}},\rho],
\end{equation}
with
\begin{equation}
    N^{\mathrm{eff}} = N + \frac{\ell}{4} \{N,P_0\}.
\end{equation}

The commutation relations between these effective generators above are given by

\begin{equation}
\begin{split}
    &[P_0^{\mathrm{eff}},P^{\mathrm{eff}}] = 0,\\
    &[N^{\mathrm{eff}},P_0^{\mathrm{eff}}] = iP - i \frac{\ell}{2} P_0 P + o\left(\ell\right) = iP^{\rm eff} + o(\ell),\\
    &[N^{\mathrm{eff}},P^{\mathrm{eff}}] = iP_0 - i \frac{\ell}{2} P^2 + o\left(\ell\right) = i P^{\rm eff}_0 + o(\ell),
\end{split}
\end{equation}
from which we observe that the effective generators close an undeformed Poincaré algebra at leading order in $\ell$. This does not mean that the effect of the deformation is trivial: the classical basis operators may be regarded as fundamental observables, but the dynamics of the system is Poincaré with respect to \textit{new} generators, the effective ones\footnote{The generator of time translations in the classical basis is $P_0$, with eigenvalue $E$. Substituting $H=P_0$ into Eq.~\eqref{Deformed evolution} gives $i\partial_t\rho=[P_0^{\mathrm{eff}},\rho]$ at leading order in the deformation. The eigenvalue of $P_0^{\mathrm{eff}}$ therefore will enter the time-dependent phase.}. Kinematics and observables are related to $P_0, P, N$, while quantum dynamics involves their effective counterparts $P_0^{\rm eff}, P^{\rm eff}, N^{\rm eff}$. This result also confirms that, even when using the effective operators, the Casimir invariant 
\begin{equation}\label{deformed casimir}
    C^{\rm eff} \equiv {P_0^{\rm eff}}^2 - {P^{\rm eff}}^2
\end{equation}
commutes with all the generators of the effective algebra at leading order.

To obtain finite transformations, we work in a fixed representation of the original generators in \eqref{poinc1+1} on a Hilbert space $\mathcal{H}$, with $\rho$ a density operator on $\mathcal{H}$ and the effective generators acting on the same space. It is a well known result that, at the one-particle level, representations of the $\kappa$-Poincaré algebra are isomorphic to the ones of the undeformed Poincaré algebra \cite{Ruegg:1994bk}. The deformed coproduct and antipode determine the infinitesimal action on $\rho$ through the prescription \eqref{Deformed evolution}. At leading order in the deformation parameter this action reduces to an ordinary commutator with an effective generator \eqref{deformedhamiltonianevol}. Consequently, for a time-independent, self-adjoint realization of $H^{\mathrm{eff}}$, the evolution operator $\mathcal{L}_{\mathrm{eff}}(\rho)=-i[H^{\mathrm{eff}},\rho]$ generates unitary conjugations, and its exponential gives
\begin{equation}\label{rhoevd}
    \rho(t)
    =e^{t\mathcal{L}_{\mathrm{eff}}}\rho(0)
    =e^{-itH^{\mathrm{eff}}}\rho(0)e^{itH^{\mathrm{eff}}}.
\end{equation}
Standard exponentiation is therefore justified by the commutator form of the resulting infinitesimal evolution, with the deformation incorporated in the effective Hamiltonian. The same reasoning applies to self-adjoint realizations of the effective spatial-translation and boost generators. Let us remark that equation \eqref{rhoevd} is an exact solution of the truncated evolution equation and thus its accuracy as a description of the full deformed dynamics is limited to the leading order in $\ell$ retained above.

\section{Effective Hamiltonian and modified neutrino oscillations}

We are now ready to explore the extent to which the deformed time evolution discussed in the previous section can affect neutrino oscillations. These oscillations are a quantum-mechanical effect occurring because of the difference between neutrino mass eigenstates and flavour eigenstates \cite{Giunti:2001kj, Giunti:2007ry} which result in an oscillating probability of observing non-electronic neutrinos originally coming from a $\beta$ decay.

We will focus on a two-flavour analysis to isolate the
interference between two mass eigenstates which will be relevant in the experimental settings we will consider. %, since in most experimental settings the probability of observing the $\tau$ flavour in the oscillations is negligible.
Denoting $\ket{\nu_1},\ket{\nu_2}$ as the mass eigenstates and $\ket{\nu_\alpha},\ket{\nu_\beta}$ as the flavour eigenstates, these are related by a rotation matrix $U$ parametrized by the mixing angle $\theta$

\begin{equation}\label{mixingmatrix}
    U=\begin{pmatrix}\cos\theta &\sin\theta\\ -\sin\theta &\cos\theta\end{pmatrix},
\end{equation}
which implies the following change of basis

\begin{equation}
\begin{cases}
    \ket{\nu_\alpha}&=\cos\theta \ket{\nu_1}+\sin\theta\ket{\nu_2}\\
    \ket{\nu_\beta}&=-\sin\theta\ket{\nu_1}+\cos\theta\ket{\nu_2}.
\end{cases}
\end{equation}
Starting from an initial flavour state $\ket{\nu_\alpha}$, in the undeformed case the time evolution of the system is governed by the Hamiltonian $H$, leading to the state:

\begin{equation}
    \ket{\psi(t)}=e^{-iHt}\ket{\nu_\alpha}=\cos\theta\,e^{-iE_1t}\ket{\nu_1}+\sin\theta \, e^{-iE_2t}\ket{\nu_2}.
\end{equation}
In the standard wave-packet description of neutrino oscillations \cite{Akhmedov:2009rb, Radics2026}, the transition probability $\mathcal{P}_{\beta\to\alpha}(t)$ between the two flavours is given by

\begin{equation}
    \mathcal{P}_{\beta\to \alpha}(t)=\abs{\braket{\nu_\beta}{\psi(t)}}^2=\sin^2(2\theta)\sin^2\left(\frac{\Delta E \, t}{2}\right)\simeq \sin^2(2\theta)\sin^2\left(\frac{\Delta m^2 \, L}{4E}\right),
\end{equation}
where $\Delta m^2=m^2_2-m^2_1$ is the squared-mass difference between mass eigenstates, $E$ is the neutrino energy, and $L$ represents the propagation distance.

We now derive the transition probability above by accounting for the effects of the deformed action of the Hamiltonian \eqref{deformedhamiltonianevol} on the neutrino propagation \cite{Akhmedov:2009rb, giunti2004theoryneutrinooscillations}. From this point onward, we identify the deformation parameter $\ell$ with the inverse of the quantum gravity scale, setting $\ell \equiv 1/E_{\rm QG}$. The evolution of the density matrix $\rho(t)$ is governed by the effective Hamiltonian \eqref{deformedhamiltoniankgalilei}, and the transition probability is given by the expectation value 

\begin{equation}
    \mathcal{P}_{\beta \to \alpha}(t) = \Tr\left(\rho(t)\ket{\nu_{\alpha}} \bra{\nu_{\alpha}} \right).    
\end{equation}
Expanding the flavour eigenstates in terms of mass eigenstates, $\ket{\nu_{\gamma}} = \sum_i U_{\gamma i}^* \ket{\Psi_i} \otimes \ket{\nu_i}$, where $\ket{\Psi_i}$ describes the momentum distribution of the wave-packet, the density matrix at a given time $t$ is obtained from \eqref{rhoevd} and reads

\begin{equation}
    \rho(t) =\sum_{i, j} U^*_{\beta i} U_{\beta j} \int d^3 p d^3 q \Psi_i(\vec{p}) \Psi_j^*(\vec{q}) e^{-i \left( E_i(\vec{p}) - \frac{1}{2E_{\rm QG}} \vec{p}^2 - E_j(\vec{q}) + \frac{1}{2E_{\rm QG}} \vec{q}^2 \right) t} \ket{\vec{p}} \bra{\vec{q}} \otimes \ket{\nu_i} \bra{\nu_j}.
\end{equation}
The transition probability is then given by

\begin{equation}\label{probability1}
    \begin{split}
        \mathcal{P}_{\beta \rightarrow \alpha}(t) &= \mathrm{Tr} \left( \rho(t) \ket{\nu_{\alpha}} \bra{\nu_{\alpha}} \right) \\
        &= \sum_{i, j} U^*_{\beta i} U_{\beta j} U^*_{\alpha j} U_{\alpha i} \int d^3 p d^3 q \Psi_i(\vec{p}) \Psi_j^*(\vec{q}) \Phi_j(\vec{q}) \Phi_i^*(\vec{p}) e^{-i \left( E_i(\vec{p}) - \frac{1}{2E_{QG}} \vec{p}^2 - E_j(\vec{q}) + \frac{1}{2E_{\rm QG}} \vec{q}^2 \right) t}\\
        &= \sum_{i, j} U^*_{\beta i} U_{\beta j} U^*_{\alpha j} U_{\alpha i} \int d^3 p d^3 q \Psi_i(\vec{p}) \Psi_j^*(\vec{q}) \Phi_j(\vec{q}) \Phi_i^*(\vec{p}) e^{-i \left( E_i^{\mathrm{eff}}(\vec{p}) - E_j^{\mathrm{eff}}(\vec{q}) \right) t},
    \end{split}
\end{equation}
where $E_i^{\mathrm{eff}}(\vec{p})=E_i(\vec{p})-\frac{1}{2E_{\rm QG}}\vec{p}^2$. 

Before proceeding, we should comment on the momentum-space normalization appearing in \eqref{probability1} above. Although the classical basis introduced in Sec.~\ref{a} preserves the ordinary mass shell, the nontrivial momentum composition encoded by the coproduct reflects the fact that momentum space has a non-trivial group manifold structure. More precisely, noncommutative plane waves on $\kappa$-Minkowski spacetime belong to the Lie group $AN(3)$, whose manifold is a patch of four-dimensional de Sitter space in which the classical basis momenta are related to embedding coordinates $(p_0, p_i, p_4)$ satisfying the geometric constraint $-p_0^2 + \vec{p}^2 + p_4^2 = \kappa^2$. As discussed in \cite{Arzano:2020jro}, writing $\kappa=E_{\rm QG}$, the corresponding left-invariant Haar measure in embedding coordinates is
\begin{equation}
    d\mu_\kappa(p)=\frac{\kappa}{p_4} dp_0\, d^3p,
\qquad
p_4=\sqrt{\kappa^2+p_0^2-\vec{p}^2},
\end{equation}
on the patch $p_4>0$, $p_0+p_4>0$. Restricting to the positive-energy
mass shell gives
\begin{equation}
    d\mu_{\kappa,i}(\vec{p})
    =\frac{\kappa}{p_{4,i}}\,
    \frac{d^3 p}{2E_i(\vec{p})},
    \qquad
    E_i(\vec{p})=\sqrt{\vec{p}^2+m_i^2},
    \qquad
    p_{4,i}=\sqrt{\kappa^2+m_i^2},
\end{equation}
where $i=1,2$ labels the neutrino mass eigenstates. The additional
geometric factor $\kappa/p_{4,i}$ is therefore constant on each
mass shell.

For each mass component, let $d\nu_i(\vec{p})=w_i(\vec{p})d^3 p$ denote the positive
measure entering the one-particle scalar product, including the chosen momentum-state normalization factors. If $\chi_i(\vec{p})$ is the amplitude normalized with respect to this measure, we define
the rescaled amplitude
\begin{equation}
    \Psi_i(\vec{p})
    =\sqrt{w_i(\vec{p})}\,\chi_i(\vec{p}).
\end{equation}
Its normalization then becomes
\begin{equation}
    \int d^3p\,|\Psi_i(\vec{p})|^2
    =
    \int d\nu_i(\vec{p})\,|\chi_i(\vec{p})|^2
    =1,
\end{equation}
separately for each $i$, with no summation over the mass label.
Since the effective translation generators act by multiplication in momentum space, this change of representation also leaves their eigenvalues and the associated propagation phases unchanged. The amplitudes $\Psi_i$ and $\Phi_i$ appearing in \eqref{probability1} are understood in this flat-measure convention.

We now restrict attention to propagation along the source–detector axis, since the propagation length $L$ is much larger than the wave-packet width, we restrict the analysis to $1+1$ dimensions. In this framework, the spatial translation is generated by \eqref{Pdeformed2}, which results in the modified translation rule

\begin{equation}
    e^{-i P^{\mathrm{eff}} L} \ket{p} = e^{-i p L} e^{i \frac{1}{2E_{\rm QG}}EpL} \ket{p} = e^{-ipL} e^{i \frac{1}{2E_{\rm QG}}(E^{\mathrm{eff}} + \frac{1}{2E_{\rm QG}} p^2) pL} \ket{p} = e^{-ipL} e^{i \frac{1}{2E_{\rm QG}} E^{\mathrm{eff}} p L} \ket{p}.
    \label{def translation}
\end{equation}
This deformation directly affects the `detector' wave-packet $\Phi_i(p)$, which describes the state detected at distance $L$. Assuming that the source and detector are characterized by wave-packets $f^{(S)}$ and $f^{(D)}$ centered at momenta $p_i$ and $p_i'$ respectively, we will have
\begin{equation}
    \begin{split}
        &\Psi_i(p) = f^{(S)}(p-p_i), \\
        &\Phi_i(p) = f^{(D)}(p-p_i') e^{-ip\left(1-\frac{1}{2E_{\rm QG}} E(p)\right)L},
    \end{split}
\end{equation}
where in $\Phi_i(p)$ appears the translation term $e^{-ip\left(1-\frac{1}{2E_{\rm QG}} E(p)\right)L}$ from the source at $x=0$ to the detector at $x=L$. Since the momentum distribution is peaked, we can perform the following approximation
 
\begin{equation}\label{Eeffexpansion}
    E_{i}^{\mathrm{eff}}(p)\simeq E_{i}^{\mathrm{eff}}(p_{i})+(p-p_{i})v_{g_{i}}^{\mathrm{eff}},
\end{equation}
with

\begin{equation}\label{expansion1}
    v_{g_i}^\mathrm{eff}=\left.\frac{\partial E_{i}^{\mathrm{eff}}}{\partial p}\right|_{p=p_{i}}=\frac{p_{i}}{E_{i}(p_{i})}- \frac{p_{i}}{E_{\rm QG}}.
\end{equation}
Notice that this is not the \textit{physical} group velocity of the wavepacket $V_g^{\rm eff} = \partial{E^{\rm eff}}/\partial{p^{\rm eff}}$ which is undeformed since the mass-shell relation between $E^{\rm eff}$ and $p^{\rm eff}$ is just the standard one.

We now employ the expansion provided in \eqref{expansion1} to evaluate the transition probability, choosing to integrate over the momentum $p$ rather than the effective momentum $p^{\mathrm{eff}}$. Although both $P$ and $P^{\mathrm{eff}}$ represent self-adjoint operators in this framework, the $p$ representation is preferred here for its simplicity and its direct connection to the standard wave-packet formalism. It simply means that we are choosing peaked wave packets with respect to the classical-basis momentum $p$. Replacing the expansion \eqref{expansion1} in \eqref{probability1}, we have

\begin{equation}
    \begin{split}
    \mathcal{P}(\beta\to\alpha,t) &= \sum_{i,j} U_{\beta i}^* U_{\beta j} U_{\alpha j}^* U_{\alpha i} \int dp \, dq \, f^{(S)}_i(p-p_i) f^{(S)*}_j(q-p_j) f^{(D)}_j(q-p'_j) f^{(D)*}_i(p-p'_i) \\
    &\times e^{ip \left[ 1-\frac{1}{2E_{\rm QG}} \big( E_i^{\rm eff}(p_i)+(p-p_i)v_{g_i}^{\rm eff} \big) \right] L} e^{-iq \left[ 1-\frac{1}{2E_{\rm QG}} \big( E_j^{\rm eff}(p_j)+(q-p_j)v_{g_j}^{\rm eff} \big) \right] L} \\
    &\times e^{-i \left( E_i^{\rm eff} (p_i) + (p-p_i) v_{g_i}^{\rm eff} - E_j^{\rm eff} (p_j) - (q-p_j) v_{g_j}^{\rm eff} \right) t}.
    \end{split}
\end{equation}
Note that, in this expression, spatial exponentials generate quadratic terms in $p$, a rigorous treatment of which would require second-order corrections in the energy expansion Eq.~\eqref{Eeffexpansion}. However, such terms only govern the dispersion of the wavepacket. Since later in the calculation we take the limit $\sigma \to 0$ to extract the plane-wave transition probability, these terms drop out; thus, for the sake of analytical simplicity, we omit the energy second-order corrections at this stage.

Let us shift the integration variables $p-p_i \to p$ and $q-p_j \to q$, and introduce $\delta_i = p_i - p'_i$ and $\delta_j = p_j - p'_j$

\begin{equation}
    \begin{split}
    \mathcal{P}(\beta\to\alpha,t) &= \sum_{i,j} U_{\beta i}^* U_{\beta j} U_{\alpha j}^* U_{\alpha i} \int dp\,dq\, f^{(S)}_i(p) f^{(S)*}_j(q) f^{(D)}_j(q+\delta_j) f^{(D)*}_i(p+\delta_i) \\
    & \times e^{i(p+p_i) \left[ 1-\frac{1}{2E_{\rm QG}} \big( E_i^{\rm eff}(p_i)+pv_{g_i}^{\rm eff} \big) \right] L} e^{-i(q+q_j) \left[ 1-\frac{1}{2E_{\rm QG}} \big( E_j^{\rm eff}(p_j)+q v_{g_j}^{\rm eff} \big) \right] L} \\ 
    & \times e^{-i \left( E_i^{\rm eff} (p_i) + p v_{g_i}^{\rm eff} - E_j^{\rm eff} (p_j) - q v_{g_j}^{\rm eff} \right) t}.
    \end{split}
\end{equation}
Factoring out the terms independent from $p$ and $q$, we obtain

\begin{equation}
    \begin{split}
    \mathcal{P}(\beta\to\alpha,t) &= \sum_{i,j} U_{\beta i}^* U_{\beta j} U_{\alpha j}^* U_{\alpha i} e^{-i \Delta E_{ij}^{\rm eff}t} e^{i p_i (1 - \frac{1}{2E_{\rm QG}} E_i(p_i)) L} e^{-i p_j (1 - \frac{1}{2E_{\rm QG}} E_j(p_j)) L} \\
    &\times \int dp\,dq\, f^{(S)}_i(p) f^{(S)*}_j(q) f^{(D)}_j(q+\delta_j) f^{(D)*}_i(p+\delta_i) e^{i p \left( 1 - \frac{1}{2E_{\rm QG}} ( E_i(p_i) + p_i v_{g_i} ) \right) L} \\
    &\times e^{-i \frac{1}{2E_{\rm QG}} v_{g_i} p^2 L} e^{-i q \left( 1 - \frac{1}{2E_{\rm QG}} ( E_j(p_j) + p_j v_{g_j} ) \right) L} e^{i \frac{1}{2E_{\rm QG}} v_{g_j} q^2 L} e^{-i (p v_{g_i}^{\rm eff} - q v_{g_j}^{\rm eff}) t} \\
    &= \sum_{i,j} U_{\beta i}^* U_{\beta j} U_{\alpha j}^* U_{\alpha i} e^{-i \Delta E_{ij}^{\rm eff}t + i \Delta p_{ij} L - i \frac{1}{2E_{\rm QG}} (p_i E_i^{\rm eff}(p_i) - p_j E_j^{\rm eff}(p_j)) L} \\
    &\times \int dp\,dq\, f^{(S)}_i(p) f^{(S)*}_j(q) f^{(D)}_j(q+\delta_j) f^{(D)*}_i(p+\delta_i) e^{i p \left( 1 - \frac{1}{2E_{\rm QG}} ( E_i(p_i) + p_i v_{g_i} ) \right) L} \\
    &e^{-i \frac{1}{2E_{\rm QG}} v_{g_i} p^2 L} e^{-i q \left( 1 - \frac{1}{2E_{\rm QG}} ( E_j(p_j) + p_j v_{g_j} ) \right) L} e^{i \frac{1}{2E_{\rm QG}} v_{g_j} q^2 L} e^{-i (p v_{g_i}^{\rm eff} - q v_{g_j}^{\rm eff}) t},
    \end{split}
\end{equation}
with $\Delta E_{ij}^{\rm eff} \equiv E_i^{\rm eff}(p_i)-E_j^{\rm eff}(p_j)$ and $\Delta p_{ij} \equiv p_i - p_j$. Note that in the exponential phase factors, terms of the form $\frac{1}{2E_{\rm QG}} E_i^{\mathrm{eff}}(p_i)$ can be simplified to $\frac{1}{2E_{\rm QG}} E_i(p_i)$ and $\frac{1}{2E_{\rm QG}} v_{g_i}^{\mathrm{eff}}$ to $\frac{1}{2E_{\rm QG}} v_{g_i}$, since their deformation terms introduce corrections of order $o\left(\frac{1}{E_{\rm QG}^2}\right)$, which are neglected within our first-order treatment. 

The next step is to reduce this representation to the two-flavour case. Defining

\begin{equation}\label{integrals}
\begin{split}
    I_{ij} &= \int dp\,dq\,f^{(S)}_i(p) f^{(S)*}_j(q)f^{(D)}_j(q+\delta_j) f^{(D)*}_i(p+\delta_i)e^{i p \left( 1 - \frac{1}{2E_{\rm QG}} ( E_i(p_i) + p_i v_{g_i} ) \right) L} \\
    &\times e^{-i \frac{1}{2E_{\rm QG}} v_{g_i} p^2 L} e^{-i q \left( 1 - \frac{1}{2E_{\rm QG}} ( E_j(p_j) + p_j v_{g_j} ) \right) L} e^{i \frac{1}{2E_{\rm QG}} v_{g_j} q^2 L} e^{-i (p v_{g_i}^{\rm eff} - q v_{g_j}^{\rm eff}) t} = \\
   &= \int dp  f^{(S)}_i(p) f^{(D)*}_i(p+\delta_i) e^{ip\left[L-v_{g_i}^{\rm eff}t-\frac{1}{2E_{\rm QG}}(E_i(p_i)+p_iv_{g_i}+pv_{g_i})L\right]}\\
   &\times \int dq f^{(S)*}_j(q) f^{(D)}_j(q+\delta_j) e^{-iq\left[L-v_{g_j}^{\rm eff}t-\frac{1}{2E_{\rm QG}}(E_j(p_j)+p_jv_{g_j}+qv_{g_j})L\right]},
\end{split}
\end{equation}
the summation expands to four terms
\begin{equation}
    \begin{split}
        \mathcal{P}(\beta\to\alpha,t) =& \sum_{i,j} U_{\beta i}^* U_{\beta j} U_{\alpha j}^* U_{\alpha i} e^{-i \Delta E_{ij}^{\rm eff}t + i \Delta p_{ij} L - i \frac{1}{2E_{\rm QG}} (p_i E_i^{\rm eff}(p_i) - p_j E_j^{\rm eff}(p_j)) L} I_{ij}\\
        =&\abs{U_{\beta 1}}^2\abs{U_{\alpha 1}}^2 I_{11}+\abs{U_{\beta 2}}^2\abs{U_{\alpha 2}}^2 I_{22}\\
        &+U_{\beta 1}^* U_{\beta 2}U_{\alpha 2}^* U_{\alpha 1}e^{-i \Delta E_{12}^{\rm eff}t + i \Delta p_{12} L - i \frac{1}{2E_{\rm QG}} (p_1 E_1^{\rm eff}(p_1) - p_2 E_2^{\rm eff}(p_2)) L} I_{12}\\
        &+U_{\beta 2}^* U_{\beta 1}U_{\alpha 1}^* U_{\alpha 2}e^{-i \Delta E_{21}^{\rm eff}t + i \Delta p_{21} L - i \frac{1}{2E_{\rm QG}} (p_2 E_2^{\rm eff}(p_2) - p_1 E_1^{\rm eff}(p_1)) L} I_{21}.
    \end{split}
\end{equation}
Let us notice that 

\begin{equation}
\begin{split}
&U_{\beta 2}^* U_{\beta 1}U_{\alpha 1}^* U_{\alpha 2}e^{-i \Delta E_{21}^{\rm eff}t + i \Delta p_{21} L - i \frac{1}{2E_{\rm QG}} (p_2 E_2^{\rm eff}(p_2) - p_1 E_1^{\rm eff}(p_1)) L} I_{21}\\
&=\left[U_{\beta 1}^* U_{\beta 2}U_{\alpha 2}^* U_{\alpha 1}e^{-i \Delta E_{12}^{\rm eff}t + i \Delta p_{12} L - i \frac{1}{2E_{\rm QG}} (p_1 E_1^{\rm eff}(p_1) - p_2 E_2^{\rm eff}(p_2)) L} I_{12}\right]^*,
\end{split}
\end{equation}
so

\begin{equation}
\begin{split}
    \mathcal{P}(\beta\to\alpha,t)&=\abs{U_{\beta 1}}^2\abs{U_{\alpha 1}}^2 I_{11}+\abs{U_{\beta 2}}^2\abs{U_{\alpha 2}}^2 I_{22}\\
    &+2 \mathfrak{Re} \left[U_{\beta 2}^* U_{\beta 1}U_{\alpha 1}^* U_{\alpha 2}e^{-i \Delta E_{21}^{\rm eff}t + i \Delta p_{21} L - i \frac{1}{2E_{\rm QG}} (p_2 E_2^{\rm eff}(p_2) - p_1 E_1^{\rm eff}(p_1)) L} I_{21}\right].
\end{split}
\end{equation}
Considered that, for the two flavours case, the matrix $U$ is \eqref{mixingmatrix}, we obtain
\begin{equation}
    \begin{split}
        \mathcal{P}(\beta\to\alpha, t) &= \frac{1}{4}\sin^2(2\theta)(I_{11}(t)+I_{22}(t))-\frac{1}{2}\sin^2(2\theta) \\
        &\mathfrak{Re} \left[e^{-i \Delta E_{21}^{\rm eff}t + i \Delta p_{21} L - i \frac{1}{2E_{\rm QG}} (p_2 E_2^{\rm eff}(p_2) - p_1 E_1^{\rm eff}(p_1)) L} I_{12}\right],
    \end{split}
\end{equation}
where the integrals $I_{ij}$ are \eqref{integrals}. Their explicit evaluation can be found in Appendix~\ref{Probability calculation}. \\

%To recover the standard plane-wave behaviour modified by our quantum gravity framework, 
We now examine the limit of sharply peaked wave-packets in momentum space, namely $\sigma_1, \sigma_2 \rightarrow 0$. From a physical perspective, if the kinematic peaks of the source and detector do not match (i.e., $\delta_1 \neq 0$ or $\delta_2 \neq 0$), the orthogonality of the momentum eigenstates in the zero-width limit causes the transition probability to vanish. Therefore we must set $\delta_1 = \delta_2 = 0$ prior to taking the limit. Under this condition, we obtain 

\begin{equation}
    \begin{split}
        &\mathcal{P}(\beta\to\alpha, t) \\
        &=\frac{1}{2}\sin^2(2\theta)\left[1-\cos\left(\left(\Delta E_{21}-\frac{1}{2E_{\rm QG}}(p_2^2-p_1^2)\right)t - \left(\Delta p_{21}  - \frac{1}{2E_{\rm QG}} (p_2 E_2 - p_1 E_1)\right) L\right)\right] \\
        &= \sin^2(2\theta) \sin^2\left[ \frac{1}{2} \left( \left(\Delta E_{21}-\frac{1}{2E_{\rm QG}}(p_2^2-p_1^2)\right)t - \left(\Delta p_{21}  - \frac{1}{2E_{\rm QG}} (p_2 E_2 - p_1 E_1)\right) L \right) \right].
    \end{split}
\end{equation}
In the undeformed limit we get the standard probability oscillation
 \begin{equation}
     \mathcal{P}(\beta\to\alpha,t)=\sin^2(2\theta)\sin^2\left(\frac{1}{2}\left(\Delta E_{21}t-\Delta p_{21}L\right)\right).
 \end{equation}
Since we observed that the dispersion relation remains undeformed, we can set the ultrarelativistic limit for the propagation time $t \simeq L$ \cite{Akhmedov:2009rb}, obtaining

\begin{equation}
    \begin{split}
        \mathcal{P}(\beta\to\alpha, L) &= \sin^2(2\theta) \sin^2\left[ \frac{1}{2} \left( \left(\Delta E_{21}-\Delta p_{21}\right)-\frac{1}{2E_{\rm QG}}\left((p_2^2-p_1^2)-(p_2 E_2 - p_1 E_1)\right)\right)L  \right]\\
        &=\sin^2(2\theta) \sin^2\left[ \frac{1}{2} \left( \frac{\Delta m^2}{2E}-\frac{1}{2E_{\rm QG}}\left((p_2^2-p_1^2)-(p_2 E_2 - p_1 E_1)\right)\right)L  \right],
    \end{split}
\end{equation}
where $E$ is the average energy. This expression comes from typical approximation in neutrinos analysis \cite{giunti2004theoryneutrinooscillations}, namely $p_1\simeq p_2\simeq p \simeq E$. Finally, performing the expansion
\begin{equation}
    p_iE_i\simeq \left(E_i-\frac{m_i^2}{2E_i}\right)E_i=E_i^2-\frac{m_i^2}{2}
\end{equation}
we end up with
\begin{equation} \label{Pdef} \begin{split}
    \mathcal{P}(\beta\to\alpha, L) =\sin^2(2\theta) \sin^2\left[\frac{\Delta m^2}{4}\left(1+\frac{1}{2}\frac{E}{E_{\rm QG}}\right)\frac{L}{E}  \right].
\end{split}\end{equation}
This result shows that, in the model considered,  quantum gravity effects manifest as a correction in the oscillation phase depending on the baseline of the experiment. The effect changes with respect to which physical quantities entering the expression are being varied. For positive \(E_{\rm QG}\), the oscillation length decreases at fixed energy. At fixed baseline, the phase acquires an energy-independent offset.

%If the energy is fixed, then Eq. \eqref{Pdef} presents a stretch of the oscillation, while if the baseline is fixed we will observe a phase shift effect.

\section{Phenomenology}
To study the physical implications of the modified oscillation probability, we first restore factors of $\hbar$ and c in the expression for the transition probability:
%some of the physical units. Here we assume that $E_{\rm QG}$ has the dimension of an energy ($[x^0, x^1] = i\frac{\hbar c}{E_{\rm QG}}  x^1$), while $\Delta m^2$ keeps the dimension of $E^2=\left[\rm GeV^2\right]$. In this typical experimental prescription, the dimensionally corrected transition probability reads 

\begin{equation}\label{dimensional probability}
    \mathcal{P}(\beta\to\alpha, L) = \sin^2(2\theta) \sin^2\left[\frac{\Delta m^2}{4\hbar c} \left( 1+ \frac{1}{2}\frac E {E_{\rm QG}} \right) \frac L E \right].
\end{equation}

The oscillation probability depends only on the ratio $L/E$ in the undeformed limit. The correction in \eqref{dimensional probability} adds a phase proportional to $L$, so that now the probability depends on $L$ and $E$ separately. At fixed energy
the oscillation length decreases while at fixed baseline the nodes move to higher energies, as illustrated in Figs.~1 and 2.

\begin{figure}[H]
    \centering
    \includegraphics[width=0.8\linewidth]{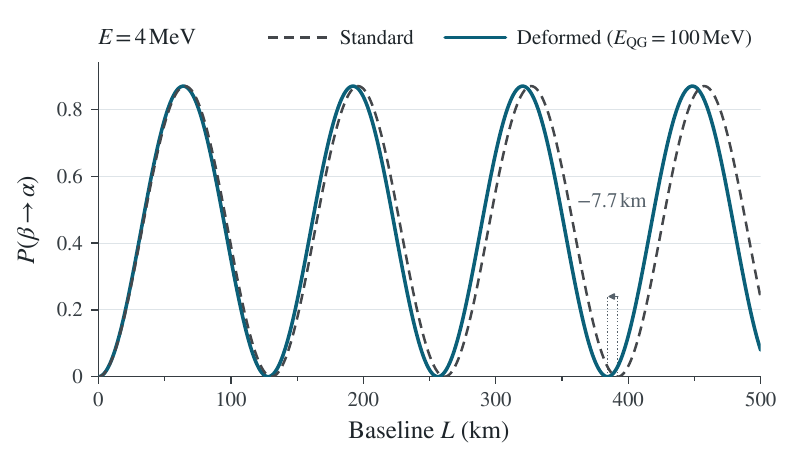}
     \caption{Comparison of the transition probability $\mathcal{P}(\beta \to \alpha)$ versus $L$ between the standard case and the deformed model. The profile is computed at a fixed reference energy $E = 4 \, \mathrm{MeV}$ taking as reference the KamLand data \cite{KamLAND:2008dgz} and arbitrarily fixing $E_{\rm QG}=100\,\mathrm{MeV}$ in order to make the deformed effects visible.}
    \label{Deformed oscillations}
\end{figure}

\begin{figure}[H]
    \centering
    \includegraphics[width=0.8\linewidth]{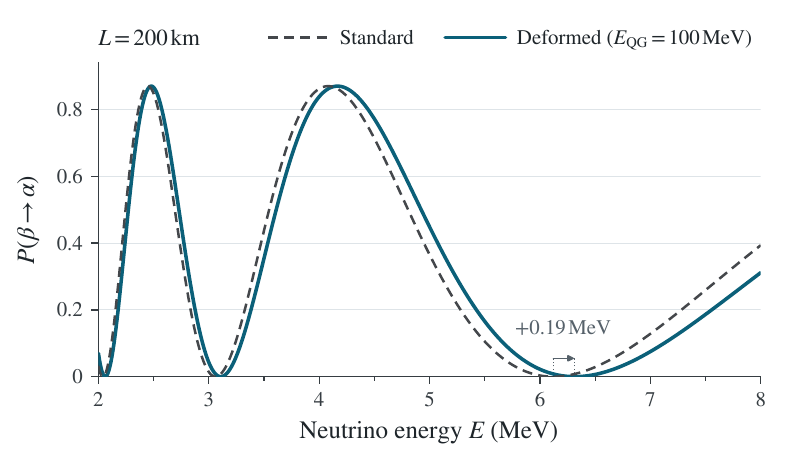}
    \caption{Comparison of the transition probability $\mathcal{P}(\beta \to \alpha)$ versus $E$ between the standard case and the deformed model. The profile is computed taking as reference the KamLand data \cite{KamLAND:2008dgz} and arbitrarily fixing $E_{\rm QG}=100\,\mathrm{MeV}$ in order to make the deformed effects visible.}
    \label{Deformed oscillations E}
\end{figure}

To characterize the resulting changes in the oscillation pattern, below we first determine the displacement of the oscillation nodes and then identify the energies at which the deformed and standard transition probabilities differ the most at fixed baseline. We also examine how the same phase correction can appear as an energy dependence of the mass-squared difference inferred using the standard vacuum formula.

\subsubsection{Zeros of oscillation probability}
The nodes of the transition probability given by \eqref{dimensional probability} are:

\begin{equation}\label{zerossin}
    \frac{\Delta m^2}{4\hbar c}\left(1+\frac{E}{2E_{\rm QG}}\right)\frac{L}{E}=n\pi,
\end{equation}
with $n\in \mathbb{Z}$. Let us consider a fixed baseline configuration where the neutrino source is located at a distance $L$ from the detector. In this scenario the source emits over a varying energy spectrum. The energy solutions for nodes of the oscillation probability are given by
\begin{equation}\label{zerosE}
    E_n %= \frac{\frac{\Delta m^2 L}{4n\pi\hbar c}}{1-\frac{\Delta m^2 L}{8n\pi\hbar cE_{\rm QG}}}=\frac{E_n^{\rm undef}}{1-\frac{E_n^{\rm undef}}{2E_{\rm QG}}} 
    \simeq E_n^{\rm undef}\left(1+\frac{E_n^{\rm undef}}{2E_{\rm QG}}\right),
\end{equation}
with
\begin{equation}
    E_n^{\rm undef}=\frac{\Delta m^2 L}{4n\pi\hbar c}.
    \label{En undef}
\end{equation}
Similarly, at fixed energy $E$ and varying $L$ the node baselines are

\begin{equation}\label{zerosL}
    L_n %= \frac{4n\pi}{\Delta m^2}\frac{E\hbar c}{1+\frac{E}{2E_{\rm QG}}}=\frac{L^{\rm undef}_n}{1+\frac{E}{2E_{\rm QG}}} 
    \simeq L^{\rm undef}_n\left(1-\frac{E}{2E_{\rm QG}}\right),
\end{equation}
with
\begin{equation}
    L^{\rm undef}_n = \frac{4n\pi}{\Delta m^2} E\hbar c .
\end{equation}
Note that, rather than relying exclusively on extreme high-energy events, Eq.~\eqref{zerosE} and Eq.~\eqref{zerosL} shift the problem of detecting deformation effects toward a precision test. Specifically, the deformation manifests as a gradual displacement of the zeros in the flavour-transition probability. Provided that sufficient statistics are available within current experimental windows, tracking this phenomenon offers a channel to constrain or detect new physics. Moreover, instead of evaluating distortions of the probability oscillations, it is possible to perform a counting test on the total number of zeros observable within a given energy-baseline interval, verifying any mismatch compared to the standard prediction.

\subsubsection{Discrepancy analysis}

To quantify the deformation of the oscillation pattern, we consider the difference between the modified and standard transition probabilities. We focus on its energy dependence at a fixed baseline, as appropriate for the experimental comparisons below. We look for the stationary points of the following function, the discrepancy between the probabilities:
\begin{equation}\label{Discrepancy}
    D = 
    \mathcal{P}-\mathcal{P}^{\rm undef} = 
    \sin^2(2\theta)\sin^2\left(\frac{\Delta m^2}{4\hbar c}\left(1+\frac{E}{2E_{\rm QG}}\right)\frac{L}{E}\right)-\sin^2(2\theta)\sin^2\left(\frac{\Delta m^2}{4\hbar c}\frac{L}{E}\right).
\end{equation}

Computing the derivative in respect of $E$ we obtain

\begin{equation}\label{dDdE}
    \frac{\partial D}{\partial E}=
    0\implies \sin\left(\frac{\Delta m^2}{2\hbar c}\left(1+\frac{E}{2E_{\rm QG}}\right)\frac{L}{E}\right)=\sin\left(\frac{\Delta m^2}{2\hbar c}\frac{L}{E}\right),
\end{equation}
which can be rewritten as
\begin{equation}
    2\sin\left(\frac{\Delta m^2L}{8\hbar cE_{\rm QG}}\right)\cos\left(\frac{\Delta m^2L}{4\hbar cE}\left(2+\frac{E}{2E_{\rm QG}}\right)\right)=0
\end{equation}
The solutions of this equation are given by

\begin{equation}
    \tilde E_n = 
    \frac{4E_{QG}\Delta m^2L}{4(2n+1)\pi\hbar c E_{QG}-\Delta m^2L} \sim 
    \tilde E_n^{(0)}\left(1+\frac{\tilde E_n^{(0)}}{4E_{\rm QG}}\right) ,
\end{equation}
with
\begin{equation}\label{En0}
    \tilde E_n^{(0)} \equiv \frac{\Delta m^2L}{(2n+1)\pi \hbar c}.
\end{equation}

At a fixed baseline, these energies identify the extrema of the leading-order difference between the deformed and standard transition probabilities. Only values of $n$ for which $\widetilde E_n^{(0)}$ lies within the experimentally accessible energy range are relevant. The explicit dependence on $n$ cancels in the magnitude of the maximal theoretical discrepancy. When deriving an experimental bound on $E_{\rm QG}$, however, the uncertainty at the selected energy must also be taken into account.

\subsubsection{Energy dependence of the effective mass-squared difference.}\label{effectivemass}

The same phase correction can also be expressed as an apparent energy dependence of the mass-squared difference. To make this interpretation explicit, we rewrite \eqref{dimensional probability} as
\begin{equation}
    \mathcal{P}(\beta\to\alpha, L) = \sin^2(2\theta) \sin^2\left[\frac{\Delta m^2_{\rm QG}(E)}{4\hbar c} \frac L E \right],
\end{equation}
with
\begin{equation}
    \Delta m^2_{\rm QG}(E)=\Delta m^2\left(1 +\frac{E}{2E_{QG}}\right).
\end{equation}
The quantity \(\Delta m^2_{\rm QG}(E)\) is therefore an apparent mass-squared difference that reproduces the modified oscillation phase; the standard neutrino masses remain energy independent. This energy dependence suggests a possible consistency check across different energy ranges, provided that the appropriate modified oscillation probabilities are properly accounted for in each dataset.

To formulate such a comparison, consider two experimental determinations, labelled $a$ and $b$, that can be interpreted in terms of $\Delta m^2_{\rm QG}(E)$ at representative energies $E_a$ and $E_b$. The same underlying mass-squared difference $\Delta m^2$ enters both predictions, giving
\begin{equation}
    \Delta m^2_{\rm QG}(E_a)-\Delta m^2_{\rm QG}(E_b)
    =\Delta m^2\frac{E_a-E_b}{2E_{\rm QG}}.
\end{equation}
Let $\Delta m^2_{{\rm exp},a}$ and $\Delta m^2_{{\rm exp},b}$ denote the corresponding values inferred using the standard oscillation framework. For independent determinations with approximately Gaussian uncertainties $\sigma_a$ and $\sigma_b$, an approximate $N\sigma$ compatibility criterion is
\begin{equation}\label{secondconstraint}
    \left|
    \Delta m^2\frac{E_a-E_b}{2E_{\rm QG}}
    -\left(
    \Delta m^2_{{\rm exp},a}
    -\Delta m^2_{{\rm exp},b}
    \right)
    \right|
    \le N\sigma_\epsilon,
\end{equation}
where
\begin{equation}
    \sigma_\epsilon=\sqrt{\sigma_a^2+\sigma_b^2}.
\end{equation}
This criterion provides a possible way to constrain $E_{\rm QG}$ by comparing mass-squared differences inferred in different energy ranges. Its application requires establishing, for each dataset, the relation between the fitted oscillation parameters and the modified propagation probability.

\section{Comparison with current data}
We now use the discrepancy analysis of the previous section to estimate the experimental sensitivity to $E_{\rm QG}$. At a fixed baseline, we evaluate the probability difference at the reference energies $\widetilde E_n^{(0)}$, obtained by taking $E_{\rm QG}\to\infty$ in $\widetilde E_n$. These energies are independent of the unknown deformation scale and suffice to evaluate the discrepancy at leading order.
We thus evaluate the transition probability at

\begin{equation}\label{maximizingE}
    \tilde E_n^{(0)} = \frac{\Delta m^2L}{(2n+1)\pi \hbar c}.
\end{equation}
At these fixed energies, the standard framework predicts a transition probability of $\mathcal{P}^{\rm undef} =\frac{1}{2} \sin^2(2\theta)$, while the deformed one, fixing the energy, is
    \begin{equation}
    \begin{split}    
    \mathcal{P}(\beta\to\alpha, L, \tilde E_n^{(0)})=\frac{1}{2}\sin^2(2\theta)\left[1+(-1)^n\frac{\Delta m^2 L}{4\hbar cE_{\rm QG}}\right]+o\left(\frac{1}{E_{\rm QG}}\right).
\end{split}
\end{equation}
It is worth noting that the correction term is so small that it is negligible, independently of the energy scale of the phenomenon, being suppressed by $E_{\rm QG}$, which is the sole energy scale appearing in the expression. Let us calculate the value of $D$, defined in Eq. \eqref{Discrepancy}, at these fixed values. At fixed energy, we obtain

\begin{equation}
    D^E_{\rm max} = (-1)^n \sin^2(2\theta)\frac{\Delta m^2 L}{8\hbar cE_{\rm QG}}+o\left(\frac{1}{E_{\rm QG}}\right).
\end{equation}
Notice that the dependence on $n$ is irrelevant, as we are interested in $\abs{D^E_{\rm max}}$. In a realistic experimental scenario, even when $E$ and $L$ continuously vary across the flux spectrum, these reference points serve as fixed sensitivity benchmarks. The measured data $\mathcal{P}_{\rm {exp}}$ (experimental) collected within these windows can be systematically compared against the unperturbed prediction.

Statistically, the deformation parameter can be constrained by demanding that the maximum theoretical deviation does not exceed the experimental uncertainty $\sigma_{\rm exp}$. Depending on the desired statistical significance, lower bounds on $E_{\rm QG}$ can be established at different confidence levels (CL). We set,

\begin{equation}\label{DmaxE}
\begin{split}
    |D_{\rm max}^E| &=\sin^2(2\theta)\frac{\Delta m^2 L}{8\hbar cE_{\rm QG}} \le N \cdot 2\sigma_{\rm exp}\\&\implies E_{\rm QG}\geq \sin^2(2\theta)\frac{\Delta m^2 L}{16 \hbar c N\cdot\sigma_{\rm exp}}.
\end{split}
\end{equation}
Here $\sigma_{\rm exp}$ denotes the one-standard-deviation experimental uncertainty at the selected point $n$. We require the maximal difference between the modified and standard transition probabilities not to exceed $2N\sigma_{\rm exp}$.

The positive dimensionless parameter $N$
sets the multiple of the uncertainty used in this comparison. The derived bound reveal a distinct scaling behaviour depending on the chosen configuration. The proportionality between $E_{\rm QG}$ and the baseline $L$ highlights that longer distances act as natural amplifiers for the anomalous phase; consequently, the absence of detectable deviations over extended baselines forces $E_{\rm QG}$ to reach higher energy scales. Although the phase correction is independent of energy at fixed baseline, the experimental sensitivity can still depend on energy through the uncertainties and the averaging over the source spectrum and baselines.

Below, we proceed to classify and evaluate the experimental bounds achievable across distinct neutrino observational windows.

\subsection{Reactor neutrinos}

We consider the KamLAND reactor antineutrino dataset \cite{KamLAND:2010fvi}, adopting the parameters $\Delta m_{21}^2 = 7.49^{+0.20}_{-0.20} \times 10^{-5} \, \rm eV^2$ and $\tan^2\theta_{12} = 0.436^{+0.102}_{-0.081}$. We determine the experimental uncertainty $\sigma_{\rm exp}$ based on the survival probability measurements published in Ref.~\cite{KamLAND:2010fvi}, Fig. 5. The vertical error bars associated with each data point represent the experimental uncertainty, consequently, we adopt these published $1\sigma$ uncertainties as $\sigma_{\rm exp}$. We specifically consider $L_0 = 180 \, \rm km$ and $L_0/ \tilde{E}^{(0)}_2 \simeq 41 \, \rm{km/MeV}$, as this corresponds to a configuration where the theoretical deviation $D$ is maximized and the experimental uncertainty is minimal compared to other local maxima of sensitivity. At these values, we have $2\sigma_{\rm exp} \simeq 0.1$. To derive a lower bound on $E_{\rm QG}$, we adopt a confidence level corresponding to $N=1$. In this analysis, the energy $E$ is kept as a variable, as this allows us to map the experimental sensitivity across the neutrino spectrum. The formula to be used is \eqref{DmaxE}, adopting the method described in the previous section.
Accounting that the average energy of reactor neutrinos is of the order of $\rm MeV$, and by substituting all the parameters in \eqref{DmaxE} we obtain, as an approximate order of magnitude,

\begin{equation}
    E_{\rm QG} \gtrsim 72  \,\mathrm{MeV}.
    %\gtrsim 10  \,\mathrm{MeV}.
\end{equation}

In a realistic experimental setup, the ideal sinusoidal oscillation pattern is modulated by the physical characteristics of the source and the detector. As detailed in \cite{KamLAND:2008dgz}, the expected neutrino survival probability must account for the specific distances to the individual nuclear reactors distributed at various baselines, as well as time-dependent flux variations and detector efficiencies. Although a rigorous analysis should account for these effects, our analytical model is developed within a first order perturbative framework and is primarily aimed at providing a qualitative estimate. Consequently, our assumptions are fully adequate to establish a preliminary constraint on the quantum gravity scale.

\subsection{Solar neutrinos and correction on $\Delta m^2$}

To derive constraints on the spacetime deformation parameter $E_{\rm QG}$ from solar neutrino data, we utilize the Super-Kamiokande IV best fit dataset \cite{Super-Kamiokande:2023jbt}, characterized by an astronomical baseline $L\simeq 1\,\rm AU\simeq 1.496\times 10^{11} \,\rm m$, $\Delta m_{21}^2=\left(6.10^{+0.95}_{-0.81}\right)\times 10^{-5} \,\rm eV^2$, $\sin^2\theta_{12} \simeq 0.306$ and a spectral range of $[3.49, 19.49] \, \rm MeV$. 

Let us note that applying the analysis previously used for reactor neutrinos reveals a severe limitation in this regime. Recalling \eqref{Discrepancy}, specifically at the energies \eqref{maximizingE}, we point out that, in order to obtain typical energy scales of solar neutrinos, the needed $n$ becomes incredibly large. Consequently, the energies maximizing $D^{E}$ become densely packed, causing the transition probability difference to oscillate rapidly on scales much finer than the experimental energy resolution. Since the experimental data points are necessarily distributed over wider bins, this rapid oscillation makes the direct maximization method inapplicable for solar neutrinos. To circumvent this limitation and still extract meaningful constraints from solar neutrino data, we can adopt an alternative approach based on the estimate of the effective mass difference between eigenstates across different energy scales presented in Subsec.~\ref{effectivemass}. 

This kind of analysis turns out to be ineffective if restricted solely to reactor neutrinos. The difference in \eqref{secondconstraint} grows with the difference between the deformation terms, which scale with energy. Evaluating this difference using reactor neutrino data alone, which span a narrow, low-energy range, would therefore yield much smaller variations, making the effect significantly harder to detect. 

We will fix $N=2$, since $\Delta m^2_r-\Delta m^2_s$ is compatible with zero within $2\sigma_\epsilon$. The measured difference between the reactor and solar mass-squared differences is
\begin{equation}
    \Delta m^2_r-\Delta m^2_s=1.39 \cdot 10^{-5}\, \mathrm{eV}^2,
\end{equation}
with the associated upper and lower uncertainties given by

\begin{equation}
\begin{split}
    \sigma_\epsilon^+&=\sqrt{{\sigma^+_r}^2+{\sigma^+_s}^2}=0.97\cdot 10^{-5}\, \mathrm{eV}^2,\\
    \sigma^-_\epsilon&=\sqrt{{\sigma^-_r}^2+{\sigma^-_s}^2}=0.83\cdot 10^{-5}\, \mathrm{eV}^2.
\end{split}
\end{equation}
We will adopt $\sigma_\epsilon=\sigma_\epsilon^+$ as convention. From Eq.\eqref{secondconstraint}, assuming $E_r\sim 1 \,\rm MeV$ and $E_s\sim 10 \,\rm MeV$ as orders of magnitude, we obtain
\begin{equation}
    E_{\rm QG}\ge \frac{1}{2N\sigma_{\epsilon}^+}\abs{E_r\Delta m^2_r- E_s\Delta m^2_s} \sim 13 \, \rm MeV.
\end{equation}

Nevertheless, since the effective deformed mass difference explicitly depends on the energy scale of the phenomenon under consideration, estimating mass parameters across vastly different energy regimes could significantly improve the bounds. Notice also that more sophisticated analyses involving fit on direct experimental data with the functional form \eqref{dimensional probability} proposed in this paper could yield much more stringent limits. Additionally, one could in principle infer $E_{\rm QG}$ directly from experimental data through a linear fit of many experimental values of the square mass difference at various energy scales. A comparison of the $\chi^2$ of the two models (undeformed versus deformed) could  suggest which model better fits current data. 

\subsection{Planck scale as quantum gravity scale}
From the previous analysis, we obtained that $\Delta m^2_{\rm QG}$ depends linearly on the energy of neutrinos and that at ordinary energy scales this effect is suppressed by the $E_{\rm QG}$ scale. Assuming that this energy scale is the Planck scale $E_{\rm P}$, we can first estimate the experimental precision required to resolve the predicted difference between solar and reactor measurements, obtaining
\begin{equation}
    \sigma_\epsilon\le \frac{1}{2NE_{\rm P}}\abs{E_r\Delta m^2_r- E_s\Delta m^2_s}\sim  \rm 10^{-27}\,eV^2.
\end{equation}

Comparing this requirement with current experimental uncertainties, which are around $\sigma_\epsilon \sim 10^{-5}\,\mathrm{eV}^2$, reveals a gap of 22 orders of magnitude. Let us estimate the sensitivity required in order to detect the effects of the Planck-scale deformation using the widest possible energy gap available from neutrino observations. We assume that the value of $\Delta m ^2 $ is not significantly different for neutrinos sitting at the extremes of the energy spectrum. We can thus write

\begin{equation}
    \sigma_\epsilon\lesssim \frac{\Delta m^2}{2E_P}(E_2-E_1),
\end{equation}
where the lower-energy is at reactor scale ($E_1\sim 1 \,\rm MeV$) and the highest-energy neutrinos currently observed, the astrophysical ones \cite{IceCube:2018cha, IceCube:2018dnn, Bozza:2025wqo}, with energies reaching the PeV scale ($E_2 \sim 10^9 \,\rm MeV$). From this setting we obtain $\sigma_\epsilon \lesssim 10^{-18}\,\rm eV^2$, a required uncertainty roughly twelve to thirteen orders of magnitude below the experimental uncertainties considered above.

It is worth emphasizing that systems with larger mass-squared differences would significantly improve the estimate, as $\Delta m^2$ acts as an amplification parameter for the effect. For instance, particle-antiparticle oscillations have been observed in heavy mesons, which behave in analogy to flavour oscillation of neutrinos \cite{Addazi:2021xuf, LHCb:2016gsk,LHCb:2021ykz,LHCb:2024hyb}. %Possibly, a future complementary perspective may be a dedicated analysis of oscillations in heavy mesons.

A naive extension of this method to the atmospheric splitting $\Delta m^2_{32}$ might appear to yield a substantially improved bound, considering its larger magnitude compared to $\Delta m^2_{21}$, combined with the higher energies ($\sim \rm GeV$) accessible at accelerator experiments. However, a quantitative comparison requires extending the present framework. Unlike $\Delta m^2_{21}$, which is measured by KamLAND and Super-Kamiokande in an effectively two flavour regime, $\Delta m^2_{32}$ is extracted from full three flavour global fits entangled with $\theta_{13}$, $\theta_{23}$ and the mass ordering\footnote{This refers to whether $m_3$ is heavier or lighter than $m_1$ and $m_2$, which fixes the sign of $\Delta m^2_{32}\equiv m_3^2-m_2^2$. Since vacuum oscillation probabilities depend on $\Delta m^2_{32}$ only through the squared sine, they are insensitive to this sign, and the ordering is instead inferred from experiments external to the present two-flavour treatment.}, and accelerator-baseline measurements are subject to matter effects, i.e. modifications of the oscillation probability induced by the coherent forward scattering of neutrinos with electrons while propagating through the Earth. A meaningful bound in this sense would require extending the present two flavour, vacuum treatment to a full three flavour framework including matter effects.

\section{Summary and outlook}

We investigated possible phenomenological signatures of noncommutative deformations of spacetime modelled by the $\kappa$-Poincaré algebra in neutrino oscillations phases. Using the prescription
of \cite{Arzano:2026gng}, we obtained the effective generators of time translations, spatial translations and boosts. To leading order in the deformation parameter, they satisfy the ordinary Poincar\'e commutation relations and reproduce the classical-basis mass Casimir.

We then used the effective time and space translations in a wave-packet treatment of neutrino oscillations to derive a deformed two-flavour transition probability. The evolution is unitary, and the leading phase correction grows linearly with the baseline and is independent of the neutrino energy at fixed baseline. This result establishes that, in the specific model considered, non-commmutative effects  manifest exclusively as an energy independent shift of the oscillation phase, in contrast to decoherence and time-of-flight signatures considered in previous studies of deformed and broken relativistic symmetry phenomenology \cite{Amelino-Camelia:2025lqn, DEsposito:2023psn,Lisi:2000zt,Christian:2004xb}. 

The phase correction breaks the standard $L/E$ scaling and displaces the oscillation nodes to higher energies at fixed baseline and to shorter baselines at fixed energy, as given by Eqs.~\eqref{zerosE}
and \eqref{zerosL}. It also gives rise to an apparent energy dependence of the mass-squared splitting inferred using the standard oscillation formula.

Starting from current experimental datasets, we derived lower bounds on the quantum gravity energy scale by evaluating the deviation $D$ (Eq. \eqref{Discrepancy}) at the configurations where it is maximized. Specifically, by analyzing the KamLAND reactor antineutrino dataset, we established a lower bound of $E_{\rm QG} \gtrsim 72\, \rm{MeV}$. 
For solar neutrinos, averaging over many oscillation periods removes sensitivity to the phase shift. 
%Furthermore, while the previous method is inapplicable for solar neutrino data due to high oscillation modes ($n \sim 10^6$), 
We circumvented this limitation by comparing effective mass squared differences across distinct energy regimes (reactor and solar scales), we obtained a bound of $E_{\rm QG} \gtrsim 13 \, \rm MeV$. 

\begin{table}[htbp]
    \centering
    \setlength{\tabcolsep}{12pt}
    \renewcommand{\arraystretch}{1.3}
    \begin{adjustbox}{width=\textwidth}
    \begin{tabular}{llll}
        \hline
        \textbf{Type of neutrinos} & \textbf{Experiment} &\textbf{Method} & \textbf{Result} \\ \hline
        Reactor antineutrinos & KamLand & Probability discrepancy analysis & $E_{\rm QG} \gtrsim 72 \, \mathrm{MeV}$ \\ 
        Solar neutrinos \& reactor antineutrinos & Super-Kamiokande IV \& KamLAND & Effective mass-squared scaling & $E_{\rm QG} \gtrsim 13 \, \mathrm{MeV}$ \\
        Astrophysical \& reactor antineutrinos & IceCube \& KamLAND & Effective mass-squared scaling & $\sigma_\epsilon \lesssim 10^{-18} \, \mathrm{eV}^2$ \\\hline
    \end{tabular}
    \end{adjustbox}
    \caption{Summary of the results obtained from different neutrino datasets and methods.}
    \label{tab:qg_bounds}
\end{table}

Although these limits lie below the constraints typically derived from high-energy astrophysical observations \cite{FermiGBMLAT:2009nfe, IceCube:2017qyp}, they open a new conceptually distinct window for quantum gravity phenomenology. By shifting the focus from standard time-of-flight dispersion to coherent phase interference, our results prove that deformed symmetries leave distinctive imprints on precision flavour physics. Furthermore, exploiting the discrepancy between effective mass parameters across different regimes provides a novel analytical tool. This approach effectively translates the search for deformed spacetime from cosmic distances to highly controlled solar and terrestrial datasets, offering a complementary phenomenological framework ready to be integrated into the precision programs of next-generation neutrino observatories.

Future studies incorporating complete experimental datasets, which fully account for the smearing and dampening effects present in realistic reactor curves, could enable more rigorous fits and tighter bounds on $E_{\rm QG}$. A further natural extension of this work is the generalization of the present two-flavour, vacuum treatment to a full three-flavour framework. Given the larger magnitude of $\Delta m^2_{32}$ and the higher energies involved, this extension is expected to allow access to a more sensitive regime, provided that the three flavour physics is properly developed. A promising avenue for future work is the extension of this analysis to neutral kaon and heavy meson systems, where quantum gravity induced effects have historically been probed through precision $K^0-\bar{K}^0$ and $B^0-\bar{B}^0$ interferometry \cite{CPLEAR:1995fsp, Addazi:2021xuf, LHCb:2016gsk,LHCb:2021ykz,LHCb:2024hyb}, and which could offer a complementary probe of $E_{\rm QG}$, given the exceptional precision achieved by these experiments. Such an extension would, however, require a dedicated analysis of how deformed
translations affect neutral-meson mixing. We leave a quantitative investigation of these systems to future work.

\section{Acknowledgments}
M.A., M.R. and P.P. acknowledge support from the INFN Iniziativa Specifica QUAGRAP and from the European COST Actions BridgeQG CA23130 and CaLISTA CA21109. A.D.P. and P.P. acknowledge support from the COST Action RQI CA23115. A.D.P. and M.C. would like to thank Veronica Oliviero for the fruitful discussions. M.A. and M.C. acknowledge useful discussions with Stefano Morisi.
\newpage
\appendix

\section{Aside on deformed time evolutions and Hopf $*$-algebras}

In this section of the appendix, we review some mathematical aspects of Hopf algebras which are useful for quantum physics. Observables in a quantum theory are known to form a complex $C^*$-algebra \cite{doi:10.1142/7038}; when working with quantum spacetime, one has to account for the co-algebra structure of the theory, specifically implementing the coproduct and the antipode, besides the $*$-operation (concretely, the $\dagger$ from operator theory). The structure one obtains is called a Hopf $C^*$-algebra (or Hopf $*$-algebras, if one drops the assumption of norm closure) \cite{VAES_DAELE_2001}.

We know that given a vector $\psi$ in a Hilbert space $\mathcal{H}$ with a Hopf $C^*$-algebra $\mathfrak{A}$ acting on it, the antipode $S$ implements an action $\triangleright$ defined as

\begin{equation}
    \langle X \triangleright f , \psi \rangle \equiv \langle f, S(X) \psi \rangle, \, \forall f \in \mathcal{H}^*.
\end{equation}
At the same time, we have a $*$-structure implementing the hermitian adjoint

\begin{equation}
    \bra{X \, \omega}\ket{\psi} = \bra{\omega} X^{\dagger} \ket{\psi}, \, \forall \psi, \omega \in \mathcal{H}.
\end{equation}
Due to Riesz representation theorem, there is a vector $\omega_f \in \mathcal{H}$ associated to each element in $\mathcal{H}^*$ and viceversa:

\begin{equation}
    \langle f, \psi \rangle = \bra{\omega_f} \ket{\psi}.
\end{equation}
Putting everything together,

\begin{equation}
    \langle X \triangleright f , \psi \rangle = \langle f, S(X) \psi \rangle = \bra{\omega_f} S(X) \ket{\psi} = \bra{S(X)^{\dagger} \omega_f} \ket{\psi}
\end{equation}
and so the Riesz representative of $X \triangleright f$ is $\omega_{X \triangleright f} = S(X)^{\dagger} \omega_f$. Notice that

\begin{equation}
    \langle X \triangleright f, \psi \rangle \neq \bra{X \omega_f} \ket{\psi}
\end{equation}
and indeed $\omega_{X \triangleright f} \neq X \omega_f$, but it uses instead both $S$ and $\dagger$ on $X$. So what should we use in quantum mechanics?

Quantum mechanics is formulated as a theory in a Hilbert space where inner products determine probability amplitudes. Following this axiom as it is, we should use $\bra{X \omega}$ rather than $X \triangleright f$ to determine probabilities and measurement outcomes: indeed, the reference to functionals can be avoided, if one just uses inner products between vectors. The deformation appears explicitly when one wants to represent $X \triangleright f$ as a vector $\omega_{X \triangleright f} = S(X)^{\dagger} \omega_f$. 

To compactify the notation, we may define two actions on bras, namely a \textit{right} action

\begin{equation}
    (\bra{\omega})(X) \equiv \bra{X \omega} = \bra{\omega} X^{\dagger}
\end{equation}
and a \textit{left} action

\begin{equation}
    (X) (\bra{\omega}) \equiv \bra{\omega_{X \triangleright f}} = \bra{\omega} S(X).
\end{equation}
To support the thesis that the correct action to be used in quantum mechanics for the dynamic evolution of a bra is the \textit{right} action, let us consider the following example. Suppose we have an undeformed action on the one-particle ket state vectors:

\begin{equation}
    i \partial_t \ket{\psi(t)} = P_0 \ket{\psi(t)} \implies \ket{\psi(t)} = e^{- i P_0 t} \ket{\psi_0}.
\end{equation}
One may naively assume that the evolution is undeformed. However, observable quantities are computed via expectation values, which always involve bras too. Assuming the action on bras involves the antipodes \cite{Arzano:2014cya, Arzano:2022nlo} through the \textit{left} action defined above, the resulting expectation value is still deformed: 

\begin{equation}
    \bra{\psi(t)} = \bra{\psi_0} e^{-i S(P_0) t} = \bra{\psi_0} e^{i P_0 t} e^{- i \ell P^2 t},
\end{equation}

\begin{equation}\label{bra evolution}
    \langle A(t) \rangle = \bra{\psi_0} e^{i P_0 t} e^{- i \ell P^2 t} A e^{- i P_0 t} \ket{\psi_0} = \Tr \left( \ket{\psi_0} \bra{\psi_0} e^{i P_0 t} e^{- i \ell P^2 t} A e^{- i P_0 t} \right).
\end{equation}
Notice, however, that this is in contrast to the prescription provided by the deformed adjoint action, where

\begin{equation}
    \langle A(t) \rangle = \Tr \left( \ket{\psi_0} \bra{\psi_0} e^{i P_0 t} e^{- \frac{i}{2} \ell P^2 t} A e^{ \frac{i}{2} \ell P^2 t} e^{- i P_0 t} \right),
    \label{Sym}
\end{equation}
which is a sort of symmetrized version of equation \eqref{bra evolution}. The latter is self-consistent because the Heisenberg time evolution of observables is given in the form $U^{\dagger} (\cdot) U$. In \eqref{bra evolution}, instead, the observable evolves as $U_1^{\dagger} A U_2$ with $e^{- i P_0 t} e^{i \ell P^2 t} \equiv U_1 \neq U_2 \equiv e^{- i P_0 t}$. This poses an issue, since such a transformation does not preserve the spectrum of $A$; in general, the main problem is that $A$ does not even remain self-adjoint and $\langle A (t) \rangle$ is not guaranteed to stay real for all $t$. One could assume the difficulty may be overcome by correspondingly defining a different inner product in the Hilbert space, via a metric operator $M$ such that $(\cdot, \cdot) \equiv \bra{\cdot} M \ket{\cdot}$. In order for this inner product to be properly defined, $M$ must be a self-adjoint, positive-definite operator.
Then, expectation values are to be computed as

\begin{equation}
    \langle A \rangle = (\psi, A \psi) = \bra{\psi} M A \ket{\psi}.
\end{equation}
However, $M$ cannot realize the needed symmetrization with respect to the inner product $\bra{\cdot} \ket{\cdot}$:

\begin{equation}
    \langle A(t) \rangle = \left( \psi(t), A \psi(t) \right) = \bra{\psi_0} U_1^{\dagger} M A U_2 \ket{\psi_0}
\end{equation}
still yields an ill-defined Heisenberg evolution for $A(t)$, since $U_1$ and $U_2$ differ by a unitary with complex spectrum, while $M$ is self-adjoint. As a result, the assumption of $\ket{\psi}$ evolving standardly and $\bra{\psi}$ evolving with the antipode results in a breakdown of the core foundations of quantum mechanics.

So what does the antipode do? Where does it appear in physics?
The antipode appears whenever we are doing kinematic considerations, such as computing observables (the concepts of \textit{total} and \textit{opposite} momentum involve the coproduct and the antipode, respectively), but not in quantum dynamics or operations, which uses the $\dagger$ instead\footnote{This is perfectly compatible with the deformed adjoint action prescription.}.

A property of Hopf $C^*$-algebras is that \cite{10.1063/1.530384}

\begin{equation}
    \dagger \circ S \circ \dagger \circ S = \mathrm{Id}
    \label{compatibility}
\end{equation}
i.e. the involution $\dagger$ commutes with the antipode up to an inverse (if it is invertible):

\begin{equation}
    S(X)^{\dagger} = S^{-1}(X^{\dagger}).
\end{equation}
As a result, $\omega_{X \triangleright f}$ can also be written as $S^{-1}(X^{\dagger}) \omega_f$. This means that

\begin{equation}
    \omega_{X^{\dagger} \triangleright (X \triangleright f)} = S(X^{\dagger})^{\dagger} S(X)^{\dagger} \omega_f = S(X^{\dagger} X)^{\dagger} \omega_f = S^{-1}(X^{\dagger} X) \omega_f.
\end{equation}
If $X^{\dagger} X = \mathbbm{1}$, then $\omega_{X^{\dagger} \triangleright (X \triangleright f)} = \omega_f$.

Let us now check if that condition is compatible with the self-adjointedness (or skew-adjointedness, depending on the physicists' vs mathematicians' convention) of the generators.

\begin{equation}
    \begin{split}
        S(P_0)^{\dagger} &= - P_0^{\dagger} + \ell {P_1^{\dagger}}^2 + o(\ell) = \mp P_0 + \ell P_1^2 + o(\ell), \\
        S(S(P_0)^{\dagger}) &= \mp S(P_0) + \ell S(P_1)^2 + o(\ell) = \pm P_0 \mp \ell P_1^2 + \ell P_1^2 + o(\ell), \\
        S(S(P_0)^{\dagger})^{\dagger} &= P_0 \mp \ell P_1^2 + \ell P_1^2 + o(\ell),
    \end{split}
    \label{P_0}
\end{equation}

\begin{equation}
    \begin{split}
        S(P_1)^{\dagger} &= - P_1^{\dagger} + \ell P_1^{\dagger} P_0^{\dagger} + o(\ell) = \mp P_1 + \ell P_1 P_0 + o(\ell), \\
        S(S(P_1)^{\dagger}) &= \mp S(P_1) + \ell S(P_0) S(P_1) + o(\ell) = \pm P_1 \mp \ell P_1 P_0 + \ell P_0 P_1 + o(\ell), \\
        S(S(P_1)^{\dagger})^{\dagger} &= P_1 \mp \ell P_1 P_0 + \ell P_0 P_1 + o(\ell),
    \end{split}
    \label{P_1}
\end{equation}

\begin{equation}
    \begin{split}
        S(N)^{\dagger} &= - N^{\dagger} - \ell N^{\dagger} P_0^{\dagger} + o(\ell) = \mp N - \ell N P_0 + o(\ell), \\
        S(S(N)^{\dagger}) &= \mp S(N) - \ell S(P_0) S(N) + o(\ell) = \pm N \pm \ell P_0 N - \ell P_0 N + o(\ell), \\
        S(S(N)^{\dagger})^{\dagger} &= N \pm \ell P_0 N - \ell P_0 N + o(\ell),
    \end{split}
    \label{N}
\end{equation}
%\begin{equation}
    %\begin{split}
        %S(N)^{\dagger} &= - N^{\dagger} - \frac{\ell}{2} (P_0^{\dagger} - P_0^{\dagger} N^{\dagger}) + O(\ell^2) = \mp N - \frac{\ell}{2}(\pm P_0 - P_0 N), \\
        %S(S(N)^{\dagger}) &= \mp S(N) \mp \frac{\ell}{2} S(P_0) + \frac{\ell}{2} S(P_0) S(N) + O(\ell^2) = \pm N \pm \frac{\ell}{2} (P_0 - N P_0) \pm \frac{\ell}{2} P_0 + \frac{\ell}{2} P_0 N + O(\ell^2), \\
        %S(S(N)^{\dagger})^{\dagger} &= N + \ell P_0 + [P_0, N]_{\mp} + O(\ell^2),
    %\end{split}
%\end{equation}
since $S(XY) = S(Y) S(X)$. So what we find is that the compatibility condition \ref{compatibility} suggests that we should adopt the physicists' convention. Indeed, if we assume $X_{\rm math} = i X_{\rm phys}$, then

\begin{equation}
    \begin{split}
        (\Delta X)_{\rm phys} &\equiv \Delta (X_{\rm phys}) = X_{\rm phys} \otimes \mathbbm{1} + \mathbbm{1} \otimes X_{\rm phys} + \ell X_{\rm phys}' \otimes X_{\rm phys}'' \\
        \implies (\Delta X)_{\rm math} &\equiv i (\Delta X)_{\rm phys} = X_{\rm math} \otimes \mathbbm{1} + \mathbbm{1} \otimes X_{\rm math} - i \ell X_{\rm math}' \otimes X_{\rm math}'' \\
        &\equiv \Delta_i(X_{\rm math}),
    \end{split}
\end{equation}
so that

\begin{equation}
    \begin{split}
        \Delta (X_{\rm phys}^{\dagger}) &= \Delta(X_{\rm phys}) = X_{\rm phys} \otimes \mathbbm{1} + \mathbbm{1} \otimes X_{\rm phys} + \ell X_{\rm phys}' \otimes X_{\rm phys}'' \\
        &= (\Delta X)_{\rm phys} = (\Delta X)_{\rm phys}^{\dagger} = (\Delta (X_{\rm phys}))^{\dagger \otimes \dagger},
    \end{split}
\end{equation}
and

\begin{equation}
        \Delta (X_{\rm math}^{\dagger}) = \Delta (- X_{\rm math}) = - X_{\rm math} \otimes \mathbbm{1} - \mathbbm{1} \otimes X_{\rm math} + \ell X_{\rm math}' \otimes X_{\rm math}'' = (\Delta (X_{\rm math}))^{\dagger \otimes \dagger};
\end{equation}
namely the following condition is met: $\Delta \circ \dagger = (\dagger \otimes \dagger) \circ \Delta$. In addition,

\begin{equation}
    (\Delta X)_{\rm phys}^{\dagger} = (\Delta X)_{\rm phys}, \qquad (\Delta X)_{\rm math}^{\dagger} = - (\Delta X)_{\rm math}.
\end{equation}
Notice that generally $(\Delta X)_{\rm math} \neq \Delta (X_{\rm math})$, as $(\Delta X)_{\rm math} = \Delta_i(X_{\rm math})$ instead; if one were to blindly adopt the former, $(\Delta X)_{\rm math}$ would not be skew-adjoint. The true generator in the mathematics convention is thus obtained by applying the imaginary coproduct $\Delta_i$, while in physics the total observable is computed via the real $\Delta$.
So, to have $(\Delta X)_{\rm math}$ stay skew-adjoint as it should, one would need to use an imaginary deformation parameter. The reality of the deformation parameter depends on the convention: it is real in the physicists' convention and imaginary in the mathematicians' one.

As a result, the algebra generators in equations \ref{originalstrucutre} are observables in the proper sense. Indeed, equation \ref{compatibility} is not an axiom, but rather comes from the computations \ref{P_0}-\ref{N} under the assumption that generators are self-adjoint (it holds also in the mathematics convention, but we must assume an imaginary $\ell$). This computation also rules out possible decoherence effects coming from the $i$ factor in the non-trivial part of the coproduct.
\\

The symmetrized version of time evolution \ref{Sym} also appears consistent with the algebraic approach to quantum physics, where the abstract $C^*$-algebra of observables $\mathcal{A}$ comes first, states are defined as (positive, normalized) linear functionals $\omega$ on $\mathcal{A}$ and the Hilbert space representation comes second via the GNS construction. In the algebraic vision, the adjoint map plays a more fundamental role, as time evolution is directly implemented in the Heisenberg picture via automorphisms of $\mathcal{A}$ already at the abstract level. Given a generic Lie group $G$ generated by a Lie algebra $\mathfrak{g}$, there is a natural notion of action of $G$ on $\mathfrak{g}$ through the adjoint map $g \mathfrak{g} g^{-1}, \ g \in G$. A complex $C^*$-algebra $\mathcal{A}$ can be decomposed as $\mathcal{A}_{\rm s.a.} \oplus \mathfrak{g}$, with $\mathcal{A}_{\rm s.a.}$ being a Jordan algebra modelling the physical observables of a system (the self-adjoint part of $\mathcal{A}$) and $\mathfrak{g}$ being a Lie algebra modelling generators of continuous physical symmetry transformations \cite{Facchi:2013ybo}. Multiplication by the imaginary unit identifies observables and generators: $\mathfrak{g} \cong i \mathcal{A}_{\rm s.a.}$ \cite{Baez:2020hnd}. As a result, the adjoint map naturally provides a notion of evolution by $G$ on $\mathcal{A}_{\rm s.a.}$ and can be taken to be the fundamental way to implement a transformation.

\section{Detailed Derivation of the Deformed Wave-Packet Transition Probability}

\label{Probability calculation}

In this section of the appendix, we provide the step-by-step algebraic evaluation of the Gaussian overlap integrals $I_{ij}(t)$ and the general form of the transition probability. 

We define the normalized Gaussian momentum distribution functions for the source $(S)$ and detector $(D)$ as
\begin{equation}
    f_i^{(S)}(p) = \frac{1}{(2 \pi \sigma_i^2)^{\frac{1}{4}}} e^{-\frac{p^2}{4 \sigma_i^2}}, \quad f_i^{(D)}(p) = \frac{1}{(2 \pi \sigma_i^2)^{\frac{1}{4}}} e^{-\frac{p^2}{4 \sigma_i^2}}.
\end{equation}
The integral for a generic flavour component reads:
\begin{equation}
\begin{split}
    I_{ij} &= \int dp\, e^{-\frac{p^2+ (p+\delta_i)^2}{4 \sigma_i^2}} e^{-i p^2 \frac{1}{2E_{\rm QG}} v_{g_i} L} e^{ip \left[ L - v_{g_i}^{\rm eff}t - \frac{1}{2E_{\rm QG}} \left( E_i(p_i) + p_i v_{g_i} \right) L \right]} \\
    &\times \int dq\, e^{-\frac{q^2+ (q+\delta_j)^2}{4 \sigma_j^2}} e^{-i q^2 \frac{1}{2E_{\rm QG}} v_{g_j} L} e^{iq \left[ L - v_{g_j}^{\rm eff}t - \frac{1}{2E_{\rm QG}} \left( E_j(p_j) + p_j v_{g_j} \right) L \right]}.
\end{split}
\end{equation}
Notice that this integral now contains an imaginary part multiplying $p^2$. This term comes directly from  Eq. \eqref{def translation} and is a term genuinely due to the deformation of the adjoint action. By defining the complex variables $\alpha_i \equiv \frac{1}{2\sigma_i^2} + i \frac{1}{2E_{\rm QG}} v_{g_i} L$ and $\beta_i \equiv \frac{1}{\alpha_i} \left( L - v_{g_i}^{\rm eff} t - \frac{1}{2E_{\rm QG}} \left( E_i(p_i) + p_i v_{g_i} \right) L + i \frac{\delta_i}{2\sigma_i^2}\right)$, completing the square in the complex plane, we evaluate the standard Gaussian integral 

\begin{equation}
    \begin{split}
        &\int dp\, e^{-\frac{p^2+ (p+\delta_i)^2}{4 \sigma_i^2}} e^{-i p^2 \frac{1}{2E_{\rm QG}} v_{g_i} L} e^{ip \left[ L - v_{g_i}^{\rm eff}t - \frac{1}{2E_{\rm QG}} \left( E_i(p_i) + p_i v_{g_i} \right) L \right]}= \\
        &= e^{-\frac{\delta_i^2}{4 \sigma_i^2}} \int dp\, e^{- \alpha_i (p^2 - i p \beta_i)} = e^{-\frac{\delta_i^2}{4 \sigma_i^2}} e^{- \alpha_i \frac{\beta_i^2}{4}} \sqrt{\frac{\pi}{\alpha_i}}= \\
        &=\sqrt{\pi} e^{-\frac{\delta_i^2}{4 \sigma_i^2}} \exp{- \frac{\left( L - v_{g_i}^{\rm eff}t - \frac{1}{2E_{\rm QG}} \left( E_i(p_i) + p_i v_{g_i} \right) L + i \frac{\delta_i}{2\sigma_i^2} \right)^2}{4\left( \frac{1}{2\sigma_i^2} + i \frac{1}{2E_{\rm QG}} v_{g_i} L \right)}} \left( \frac{1}{2\sigma_i^2} + i \frac{1}{2E_{\rm QG}} v_{g_i} L \right)^{-\frac{1}{2}}.
    \end{split}
\end{equation}
The result is

\begin{equation}
    \begin{split}
        I_{ij}(t) &= e^{- \left( \frac{\delta_i^2}{4 \sigma_i^2} + \frac{\delta_j^2}{4 \sigma_j^2} \right)} \frac{e^{\frac{\left( \delta_i - 2i \sigma_i^2 \left( L - v_{g_i}^{\rm eff}t - \frac{1}{2E_{\rm QG}} \left( E_i(p_i) + p_i v_{g_i} \right) L \right) \right)^2}{8 \sigma_i^2\left( 1 + 2i \sigma_i^2 \frac{1}{2E_{\rm QG}} v_{g_i} L \right)}}}{\sqrt{1 + 2i \sigma_i^2 \frac{1}{2E_{\rm QG}} v_{g_i} L}} \frac{e^{ \frac{\left( \delta_j + 2i \sigma_j^2 \left( L - v_{g_j}^{\rm eff}t - \frac{1}{2E_{\rm QG}} \left( E_j(p_j) + p_j v_{g_j} \right) L \right) \right)^2}{8 \sigma_j^2 \left( 1 - 2i \sigma_j^2 \frac{1}{2E_{\rm QG}} v_{g_j} L \right)}}}{\sqrt{1 - 2i \sigma_j^2 \frac{1}{2E_{\rm QG}} v_{g_j} L}}
    \end{split}
\end{equation}
Consequently, by performing the integration over the individual momentum components, the diagonal contribution yields

\begin{equation}
\begin{split}
    I_{11}(t)+I_{22}(t) &= e^{- \frac{\delta_1^2}{ 2\sigma_1^2}} \frac{e^{\frac{\left( \delta_1 - 2i \sigma_1^2 \left( L - v_{g_1}^{\rm eff}t - \frac{1}{2E_{\rm QG}} \left( E_1(p_1) + p_1 v_{g_1} \right) L \right) \right)^2}{8 \sigma_1^2\left( 1 + 2i \sigma_1^2 \frac{1}{2E_{\rm QG}} v_{g_1} L \right)}}}{\sqrt{1 + 2i \sigma_1^2 \frac{1}{2E_{\rm QG}} v_{g_1} L}} \frac{e^{ \frac{\left( \delta_1 + 2i \sigma_1^2 \left( L - v_{g_1}^{\rm eff}t - \frac{1}{2E_{\rm QG}} \left( E_1(p_1) + p_1 v_{g_1} \right) L \right) \right)^2}{8\sigma_1^2 \left( 1 - 2i \sigma_1^2 \frac{1}{2E_{\rm QG}} v_{g_1} L \right)}}}{\sqrt{1 - 2i \sigma_1^2 \frac{1}{2E_{\rm QG}} v_{g_1} L}} \\
    &+ e^{- \frac{\delta_2^2}{ 2\sigma_2^2}} \frac{e^{\frac{\left( \delta_2 - 2i \sigma_2^2 \left( L - v_{g_2}^{\rm eff}t - \frac{1}{2E_{\rm QG}} \left( E_2(p_2) + p_2 v_{g_2} \right) L \right) \right)^2}{8 \sigma_2^2\left( 1 + 2i \sigma_2^2 \frac{1}{2E_{\rm QG}} v_{g_2} L \right)}}}{\sqrt{1 + 2i \sigma_2^2 \frac{1}{2E_{\rm QG}} v_{g_2} L}} \frac{e^{ \frac{\left( \delta_1 + 2i \sigma_2^2 \left( L - v_{g_2}^{\rm eff}t - \frac{1}{2E_{\rm QG}} \left( E_2(p_2) + p_2 v_{g_2} \right) L \right) \right)^2}{8\sigma_2^2 \left( 1 - 2i \sigma_2^2 \frac{1}{2E_{\rm QG}} v_{g_2} L \right)}}}{\sqrt{1 - 2i \sigma_2^2 \frac{1}{2E_{\rm QG}} v_{g_2} L}} \\
    &= e^{- \frac{\delta_1^2}{ 2\sigma_1^2}} \frac{e^{\frac{\left( \delta_1 - 2i \sigma_1^2 \left( L - v_{g_1}^{\rm eff}t - \frac{1}{2E_{\rm QG}} \left( E_1(p_1) + p_1 v_{g_1} \right) L \right) \right)^2}{8 \sigma_1^2\left( 1 + 2i \sigma_1^2 \frac{1}{2E_{\rm QG}} v_{g_1} L \right)} + \frac{\left( \delta_1 + 2i \sigma_1^2 \left( L - v_{g_1}^{\rm eff}t - \frac{1}{2E_{\rm QG}} \left( E_1(p_1) + p_1 v_{g_1} \right) L \right) \right)^2}{8\sigma_1^2 \left( 1 - 2i \sigma_1^2 \frac{1}{2E_{\rm QG}} v_{g_1} L \right)}}}{\sqrt{1 + 4 \sigma_1^4 \frac{1}{4E_{\rm QG}^2} v_{g_1}^2 L^2}} \\
    &+ e^{- \frac{\delta_2^2}{ 2\sigma_2^2}} \frac{e^{\frac{\left( \delta_2 - 2i \sigma_2^2 \left( L - v_{g_2}^{\rm eff}t - \frac{1}{2E_{\rm QG}} \left( E_2(p_2) + p_2 v_{g_2} \right) L \right) \right)^2}{8 \sigma_2^2\left( 1 + 2i \sigma_2^2 \frac{1}{2E_{\rm QG}} v_{g_2} L \right)} + \frac{\left( \delta_2 + 2i \sigma_2^2 \left( L - v_{g_2}^{\rm eff}t - \frac{1}{2E_{\rm QG}} \left( E_2(p_2) + p_2 v_{g_2} \right) L \right) \right)^2}{8\sigma_2^2 \left( 1 - 2i \sigma_2^2 \frac{1}{2E_{\rm QG}} v_{g_2} L \right)}}}{\sqrt{1 + 4 \sigma_2^4 \frac{1}{4E_{\rm QG}^2} v_{g_2}^2 L^2}} \\
    &= e^{- \frac{\delta_1^2}{ 2\sigma_1^2}} \frac{e^{\frac{\delta_1^2 - 4 \sigma_1^4 \left( L-v_{g_1}^{\rm eff}t - \frac{1}{2E_{\rm QG}}(E_1(p_1)+p_1 v_{g_1})L \right) \left( L-v_{g_1}^{\rm eff}t - \frac{1}{2E_{\rm QG}}(E_1(p_1)+(p_1-2 \delta_1) v_{g_1})L \right)}{4 \sigma_1^2 \left( 1 + 4 \sigma_1^4 \frac{1}{4E_{\rm QG}^2} v_{g_1}^2 L^2 \right)}}}{\sqrt{1 + 4 \sigma_1^4 \frac{1}{4E_{\rm QG}^2} v_{g_1}^2 L^2}} \\
    &+ e^{- \frac{\delta_2^2}{ 2 \sigma_2^2}} \frac{e^{\frac{\delta_2^2 - 4 \sigma_2^4 \left( L-v_{g_2}^{\rm eff}t - \frac{1}{2E_{\rm QG}}(E_2(p_2)+p_2 v_{g_2})L \right) \left( L-v_{g_2}^{\rm eff}t - \frac{1}{2E_{\rm QG}}(E_2(p_2)+(p_2-2 \delta_2) v_{g_2})L \right)}{4 \sigma_2^2 \left( 1 + 4 \sigma_2^4 \frac{1}{4E_{\rm QG}^2} v_{g_2}^2 L^2 \right)}}}{\sqrt{1 + 4 \sigma_2^4 \frac{1}{4E_{\rm QG}^2} v_{g_2}^2 L^2}},
\end{split}
\end{equation}
while the real part of the non-diagonal elements is
{\small
\begin{equation}
    \begin{split}
        &\mathfrak{Re} \left[ e^{-i \Delta E_{21}^{\rm eff}t + i \Delta p_{21} L - i \frac{1}{2E_{\rm QG}} (p_2 E_2^{\rm eff}(p_2) - p_1 E_1^{\rm eff}(p_1)) L} I_{21}(t) \right] \\
        = &e^{- \left( \frac{\delta_1^2}{4 \sigma_1^2} + \frac{\delta_2^2}{4 \sigma_2^2} \right)} \mathfrak{Re} \left[ \frac{e^{-i \Phi}}{\sqrt{1 + \theta_1 \theta_2 + i (\theta_1 - \theta_2)}} e^{\frac{\left( \delta_1 -i \lambda_1 \right)^2}{8 \sigma_1^2\left( 1 + i \theta_1 \right)}} e^{ \frac{\left( \delta_2 + i \lambda_2 \right)^2}{8 \sigma_2^2 \left( 1 - i \theta_2 \right)}} \right] \\    
        = &e^{- \left( \frac{\delta_1^2}{4 \sigma_1^2} + \frac{\delta_2^2}{4 \sigma_2^2} \right)} \mathfrak{Re} \left[ \frac{e^{-i \Phi} e^{\frac{\delta_1^2-\lambda_1^2 - 2 \delta_1 \lambda_1 \theta_1 - i \left( 2 \delta_1 \lambda_1 + (\delta_1^2-\lambda_1^2) \theta_1 \right)}{8 \sigma_1^2 (1+\theta_1^2)}} e^{\frac{\delta_2^2 - \lambda_2^2 - 2 \delta_2 \lambda_2 \theta_2 + i \left( 2 \delta_2 \lambda_2 + (\delta_2^2 - \lambda_2^2) \theta_2 \right)}{8 \sigma_2^2 (1+\theta_2^2)}}}{\sqrt{1 + \theta_1 \theta_2 +i (\theta_1 - \theta_2)}} \right] \\
        = &e^{- \left( \frac{\delta_1^2}{4 \sigma_1^2} + \frac{\delta_2^2}{4 \sigma_2^2} \right)} e^{\frac{\delta_1^2-\lambda_1^2 - 2 \delta_1 \lambda_1 \theta_1}{8 \sigma_1^2 (1+\theta_1^2)}} e^{\frac{\delta_2^2-\lambda_2^2 - 2 \delta_2 \lambda_2 \theta_2}{8 \sigma_2^2 (1+\theta_2^2)}} \mathfrak{Re} \left[ \frac{ e^{-i \left\{ \Phi + \frac{ \left( 2 \delta_1 \lambda_1 + (\delta_1^2-\lambda_1^2) \theta_1 \right)}{8 \sigma_1^2 (1+\theta_1^2)} - \frac{ \left( 2 \delta_2 \lambda_2 + (\delta_2^2-\lambda_2^2) \theta_2 \right)}{8 \sigma_2^2 (1+\theta_2^2)} \right\}} }{\sqrt{1 + \theta_1 \theta_2 + i (\theta_1 - \theta_2)}} \right] \\
        = &e^{- \left( \frac{\delta_1^2}{4 \sigma_1^2} + \frac{\delta_2^2}{4 \sigma_2^2} \right)} e^{\frac{\delta_1^2-\lambda_1^2 - 2 \delta_1 \lambda_1 \theta_1}{8 \sigma_1^2 (1+\theta_1^2)}} e^{\frac{\delta_2^2-\lambda_2^2 - 2 \delta_2 \lambda_2 \theta_2}{8 \sigma_2^2 (1+\theta_2^2)}} \\
        &\times \frac{\left[\cos\left(\frac{1}{8}\left(8\Phi+\frac{2\delta_1\lambda_1+\delta_1^2\theta_1-\lambda_1^2\theta_1}{\sigma_1^2(1+\theta_1^2)}+\frac{-2\delta_2\lambda_2-\delta_2^2\theta_2+\lambda_2^2\theta_2}{\sigma_2^2(1+\theta_2^2)}+4 \arctan\left( \frac{\theta_1 - \theta_2}{1 + \theta_1 \theta_2} \right)\right)\right)\right]}{\left(\left(1+\theta_1^2\right)\left(1+\theta_2^2\right)\right)^\frac{1}{4}}=\\
        =&e^{- \left( \frac{\delta_1^2}{4 \sigma_1^2} + \frac{\delta_2^2}{4 \sigma_2^2} \right)} \\
        &\times e^{\frac{\delta_1^2-\left(2\sigma_1^2 \left( L - v_{g_1}^{\rm eff}t - \frac{1}{2E_{\rm QG}} \left( E_1(p_1) + p_1 v_{g_1} \right) L \right)\right)^2 - 4 \delta_1 \left(2\sigma_1^2 \left( L - v_{g_1}^{\rm eff}t - \frac{1}{2E_{\rm QG}} \left( E_1(p_1) + p_1 v_{g_1} \right) L \right)\right) \sigma_1^2 \frac{1}{2E_{\rm QG}} v_{g_1} L}{8 \sigma_1^2 (1+(2\sigma_1^2 \frac{1}{2E_{\rm QG}} v_{g_1} L)^2)}} \\
        &\times e^{\frac{\delta_2^2-\left(2\sigma_2^2 \left( L - v_{g_2}^{\rm eff}t - \frac{1}{2E_{\rm QG}} \left( E_2(p_2) + p_2 v_{g_2} \right) L \right)\right)^2 - 4 \delta_2 \left(\sigma_2^2 \left( L - v_{g_2}^{\rm eff}t - \frac{1}{2E_{\rm QG}} \left( E_2(p_2) + p_2 v_{g_2} \right) L \right)\right) \sigma_2^2 \frac{1}{2E_{\rm QG}} v_{g_2} L}{8 \sigma_2^2 (1+(2\sigma_2^2 \frac{1}{2E_{\rm QG}} v_{g_2} L)^2)}} \\
        &\times \left[ \left(1+\left(2\sigma_1^2 \frac{1}{2E_{\rm QG}} v_{g_1} L\right)^2\right)\left(1+\left(2\sigma_2^2 \frac{1}{2E_{\rm QG}} v_{g_2} L\right)^2\right) \right]^{-\frac{1}{4}} \\
        &\times \cos\left\{\frac{1}{8}\left[8\left(\Delta E_{21}^{\rm eff}t - \Delta p_{21} L + \frac{1}{2E_{\rm QG}} (p_2 E_2^{\rm eff}(p_2) - p_1 E_1^{\rm eff}(p_1)) L\right) \right.\right. \\
        % Blocco Sigma 1
        &\quad + \left( 2\delta_1\left( 2\sigma_1^2 \left( L - v_{g_1}^{\rm eff}t - \frac{1}{2E_{\rm QG}} \left( E_1(p_1) + p_1 v_{g_1} \right) L \right)\right) + 2\delta_1^2\sigma_1^2 \frac{1}{2E_{\rm QG}} v_{g_1} L \right. \\
        &\qquad \left. - 2\left( 2\sigma_1^2 \left( L - v_{g_1}^{\rm eff}t - \frac{1}{2E_{\rm QG}} \left( E_1(p_1) + p_1 v_{g_1} \right) L \right)\right)^2\sigma_1^2 \frac{1}{2E_{\rm QG}} v_{g_1} L \right) \times \frac{1}{2\sigma_1^2\left(1+\left( 2\sigma_1^2 \frac{1}{2E_{\rm QG}} v_{g_1} L\right)^2\right)} \\
        % Blocco Sigma 2
        &\quad + \left( -2\delta_2\left( 2\sigma_2^2 \left( L - v_{g_2}^{\rm eff}t - \frac{1}{2E_{\rm QG}} \left( E_2(p_2) + p_2 v_{g_2} \right) L \right)\right) - 2\delta_2^2\sigma_2^2 \frac{1}{2E_{\rm QG}} v_{g_2} L \right. \\
        &\qquad \left. + 2\left( 2\sigma_2^2 \left( L - v_{g_2}^{\rm eff}t - \frac{1}{2E_{\rm QG}} \left( E_2(p_2) + p_2 v_{g_2} \right) L \right)\right)^2 \sigma_2^2 \frac{1}{2E_{\rm QG}} v_{g_2} L \right) \times \frac{1}{2\sigma_2^2\left(1+\left( 2\sigma_2^2 \frac{1}{2E_{\rm QG}} v_{g_2} L\right)^2\right)} \\
        % Blocco Arctan
        &\quad \left. \left. + 4 \arctan\left( \frac{\sigma_1^2 \frac{1}{2E_{\rm QG}} v_{g_1} L - \sigma_2^2 \frac{1}{2E_{\rm QG}} v_{g_2} L}{1 + \sigma_1^2 \sigma_2^2 \frac{1}{4E_{\rm QG}^2} v_{g_1}  v_{g_2} L^2} \right)\right]\right\},
    \end{split}
\end{equation}
}
with $\Phi \equiv \Delta E_{21}^{\rm eff}t - \Delta p_{21} L + \frac{1}{2E_{\rm QG}} (p_2 E_2^{\rm eff}(p_2) - p_1 E_1^{\rm eff}(p_1)) L$, $\theta_i \equiv 2 \sigma_i^2 \frac{1}{2E_{\rm QG}} v_{g_i} L$ and $\lambda_i \equiv 2 \sigma_i^2 \left( L - v_{g_i}^{\rm eff}t - \frac{1}{2E_{\rm QG}} \left( E_i(p_i) + p_i v_{g_i} \right) L \right)$. 

By combining the contributions into the general expression for a two-flavour mixing scheme, the complete transition probability $\mathcal{P}(\beta\to\alpha, t)$ becomes

\begin{equation}
\resizebox{\textwidth}{!}{%
$\begin{aligned}
        P(\beta\to\alpha, t)&=\frac{1}{4}\sin^2(2\theta)\Bigg( e^{- \frac{\delta_1^2}{2\sigma_1^2}} \frac{e^{\frac{\delta_1^2 - 4 \sigma_1^4 \left( L-v_{g_1}^{\rm eff}t - \frac{1}{2E_{\rm QG}}(E_1(p_1)+p_1 v_{g_1})L \right) \left( L-v_{g_1}^{\rm eff}t - \frac{1}{2E_{\rm QG}}(E_1(p_1)+(p_1-2 \delta_1) v_{g_1})L \right)}{4 \sigma_1^2 \left( 1 + 4\sigma_1^4 \frac{1}{4E_{\rm QG}^2} v_{g_1}^2 L^2 \right)}}}{\sqrt{1 + 4\sigma_1^4 \frac{1}{4E_{\rm QG}^2} v_{g_1}^2 L^2}} \\
        &+ e^{- \frac{\delta_2^2}{ 2\sigma_2^2}} \frac{e^{\frac{\delta_2^2 - 4\sigma_2^4 \left( L-v_{g_2}^{\rm eff}t - \frac{1}{2E_{\rm QG}}(E_2(p_2)+p_2 v_{g_2})L \right) \left( L-v_{g_2}^{\rm eff}t - \frac{1}{2E_{\rm QG}}(E_2(p_2)+(p_2-2 \delta_2) v_{g_2})L \right)}{4 \sigma_2^2 \left( 1 + 4\sigma_2^4 \frac{1}{4E_{\rm QG}^2} v_{g_2}^2 L^2 \right)}}}{\sqrt{1 + 4\sigma_2^4 \frac{1}{4E_{\rm QG}^2} v_{g_2}^2 L^2}}\Bigg)\\
        &-\frac{1}{2}\sin^2(2\theta) e^{- \left( \frac{\delta_1^2}{4 \sigma_1^2} + \frac{\delta_2^2}{4 \sigma_2^2} \right)} \\
        &\times e^{\frac{\delta_1^2-\left(2\sigma_1^2 \left( L - v_{g_1}^{\rm eff}t - \frac{1}{2E_{\rm QG}} \left( E_1(p_1) + p_1 v_{g_1} \right) L \right)\right)^2 - 4 \delta_1 \left(2\sigma_1^2 \left( L - v_{g_1}^{\rm eff}t - \frac{1}{2E_{\rm QG}} \left( E_1(p_1) + p_1 v_{g_1} \right) L \right)\right) \sigma_1^2 \frac{1}{2E_{\rm QG}} v_{g_1} L}{8 \sigma_1^2 (1+(2\sigma_1^2 \frac{1}{2E_{\rm QG}} v_{g_1} L)^2)}} \\
        &\times e^{\frac{\delta_2^2-\left(2\sigma_2^2 \left( L - v_{g_2}^{\rm eff}t - \frac{1}{2E_{\rm QG}} \left( E_2(p_2) + p_2 v_{g_2} \right) L \right)\right)^2 - 4 \delta_2 \left(\sigma_2^2 \left( L - v_{g_2}^{\rm eff}t - \frac{1}{2E_{\rm QG}} \left( E_2(p_2) + p_2 v_{g_2} \right) L \right)\right) \sigma_2^2 \frac{1}{2E_{\rm QG}} v_{g_2} L}{8 \sigma_2^2 (1+(2\sigma_2^2 \frac{1}{2E_{\rm QG}} v_{g_2} L)^2)}} \\
        &\times \left[ \left(1+\left(2\sigma_1^2 \frac{1}{2E_{\rm QG}} v_{g_1} L\right)^2\right)\left(1+\left(2\sigma_2^2 \frac{1}{2E_{\rm QG}} v_{g_2} L\right)^2\right) \right]^{-\frac{1}{4}} \\
        &\times \cos\left\{\frac{1}{8}\left[8\left(\Delta E_{21}^{\rm eff}t - \Delta p_{21} L + \frac{1}{2E_{\rm QG}} (p_2 E_2^{\rm eff}(p_2) - p_1 E_1^{\rm eff}(p_1)) L\right) \right.\right. \\
        &\quad + \left( 2\delta_1\left( 2\sigma_1^2 \left( L - v_{g_1}^{\rm eff}t - \frac{1}{2E_{\rm QG}} \left( E_1(p_1) + p_1 v_{g_1} \right) L \right)\right) + 2\delta_1^2\sigma_1^2 \frac{1}{2E_{\rm QG}} v_{g_1} L \right. \\
        &\qquad \left. - 2\left( 2\sigma_1^2 \left( L - v_{g_1}^{\rm eff}t - \frac{1}{2E_{\rm QG}} \left( E_1(p_1) + p_1 v_{g_1} \right) L \right)\right)^2\sigma_1^2 \frac{1}{2E_{\rm QG}} v_{g_1} L \right) \times \frac{1}{2\sigma_1^2\left(1+\left( 2\sigma_1^2 \frac{1}{2E_{\rm QG}} v_{g_1} L\right)^2\right)} \\
        &\quad + \left( -2\delta_2\left( 2\sigma_2^2 \left( L - v_{g_2}^{\rm eff}t - \frac{1}{2E_{\rm QG}} \left( E_2(p_2) + p_2 v_{g_2} \right) L \right)\right) - 2\delta_2^2\sigma_2^2 \frac{1}{2E_{\rm QG}} v_{g_2} L \right. \\
        &\qquad \left. + 2\left( 2\sigma_2^2 \left( L - v_{g_2}^{\rm eff}t - \frac{1}{2E_{\rm QG}} \left( E_2(p_2) + p_2 v_{g_2} \right) L \right)\right)^2 \sigma_2^2 \frac{1}{2E_{\rm QG}} v_{g_2} L \right) \times \frac{1}{2\sigma_2^2\left(1+\left( 2\sigma_2^2 \frac{1}{2E_{\rm QG}} v_{g_2} L\right)^2\right)} \\
        &\quad \left. \left. + 4 \arctan\left( \frac{\sigma_1^2 \frac{1}{2E_{\rm QG}} v_{g_1} L - \sigma_2^2 \frac{1}{2E_{\rm QG}} v_{g_2} L}{1 + \sigma_1^2 \sigma_2^2 \frac{1}{4E_{\rm QG}^2} v_{g_1}  v_{g_2} L^2} \right)\right]\right\}
\end{aligned}%
$}
\end{equation}
Finally, by setting $\delta_1 = \delta_2 = 0$ as required by momentum conservation in the plane-wave limit, and taking $\sigma_1, \sigma_2 \to 0$, the limit yields

\begin{equation}
    \begin{split}
        &\mathcal{P}(\beta\to\alpha, t)=\\
        &\frac{1}{2}\sin^2(2\theta)\left[1-\cos\left(\left(\Delta E_{21}-\frac{1}{2E_{\rm QG}}(p_2^2-p_1^2)\right)t - \left(\Delta p_{21}  - \frac{1}{2E_{\rm QG}} (p_2 E_2 - p_1 E_1)\right) L\right)\right] \\
        &= \sin^2(2\theta) \sin^2\left[ \frac{1}{2} \left( \left(\Delta E_{21}-\frac{1}{2E_{\rm QG}}(p_2^2-p_1^2)\right)t - \left(\Delta p_{21}  - \frac{1}{2E_{\rm QG}} (p_2 E_2 - p_1 E_1)\right) L \right) \right].
    \end{split}
\end{equation}

\bibliography{references}       

@article{Snyder:1946qz,
    author = "Snyder, Hartland S.",
    title = "{Quantized space-time}",
    doi = "10.1103/PhysRev.71.38",
    journal = "Phys. Rev.",
    volume = "71",
    pages = "38--41",
    year = "1947"
}

@article{Camargo:2026zuo,
    author = "Camargo, Lu{\'\i}sa Nadal and Oliveira Ferreira, Thiago and Hadjimichef, Dimiter and Vasconcellos, C{\'e}sar A. Z.",
    title = "{Neutrino oscillation in a minimal length spacetime}",
    eprint = "2606.29626",
    archivePrefix = "arXiv",
    primaryClass = "hep-ph",
    month = "6",
    year = "2026"
}

@article{Sreekumar:2026glw,
    author = "Sreekumar, Harsha and Harikumar, E.",
    title = "{Effect of gravity on Neutrino Oscillations in $κ$-deformed space-time}",
    eprint = "2603.16381",
    archivePrefix = "arXiv",
    primaryClass = "hep-ph",
    month = "3",
    year = "2026"
}

@article{Doplicher:1994tu,
    author = "Doplicher, Sergio and Fredenhagen, Klaus and Roberts, John E.",
    title = "{The Quantum structure of space-time at the Planck scale and quantum fields}",
    eprint = "hep-th/0303037",
    archivePrefix = "arXiv",
    doi = "10.1007/BF02104515",
    journal = "Commun. Math. Phys.",
    volume = "172",
    pages = "187--220",
    year = "1995"
}

@article{Addazi:2021xuf,
    author = "Addazi, A. and others",
    title = "{Quantum gravity phenomenology at the dawn of the multi-messenger era{\textemdash}A review}",
    eprint = "2111.05659",
    archivePrefix = "arXiv",
    primaryClass = "hep-ph",
    doi = "10.1016/j.ppnp.2022.103948",
    journal = "Prog. Part. Nucl. Phys.",
    volume = "125",
    pages = "103948",
    year = "2022"
}

@article{Baez:2020hnd,
    author = "Baez, John C.",
    title = "{Getting to the Bottom of Noether's Theorem}",
    eprint = "2006.14741",
    archivePrefix = "arXiv",
    primaryClass = "math-ph",
    month = "6",
    year = "2020"
}

@article{10.1063/1.530384,
    author = {Scheunert, M.},
    title = {The antipode of and star operations in a Hopf algebra},
    journal = {Journal of Mathematical Physics},
    volume = {34},
    number = {1},
    pages = {320-325},
    year = {1993},
    month = {01},
    issn = {0022-2488},
    doi = {10.1063/1.530384},
    url = {https://doi.org/10.1063/1.530384},
    eprint = {https://pubs.aip.org/aip/jmp/article-pdf/34/1/320/19213898/320\_1\_online.pdf},
}

@article{VAES_DAELE_2001, 
title={HOPF C*-ALGEBRAS}, 
volume={82},
DOI={10.1112/S002461150101276X}, 
number={2}, 
journal={Proceedings of the London Mathematical Society}, 
author={VAES, STEFAAN and DAELE, ALFONS VAN}, 
year={2001}, 
pages={337–384}
}

@book{doi:10.1142/7038,
author = {Strocchi, F},
title = {An Introduction to the Mathematical Structure of Quantum Mechanics},
publisher = {WORLD SCIENTIFIC},
year = {2008},
doi = {10.1142/7038},
address = {},
edition   = {2nd},
URL = {https://www.worldscientific.com/doi/abs/10.1142/7038},
eprint = {https://www.worldscientific.com/doi/pdf/10.1142/7038}
}

@article{Facchi:2013ybo,
    author = "Facchi, Paolo and Ferro, Leonardo and Marmo, Giuseppe and Pascazio, Saverio",
    title = "{Defining quantumness via the Jordan product}",
    eprint = "1309.4635",
    archivePrefix = "arXiv",
    primaryClass = "math-ph",
    doi = "10.1088/1751-8113/47/3/035301",
    journal = "J. Phys. A",
    volume = "47",
    pages = "035301",
    month = "9",
    year = "2013"
}

@book{Arzano:2021scz,
    author = "Arzano, Michele and Kowalski-Glikman, Jerzy",
    title = "{Deformations of Spacetime Symmetries}: {Gravity, Group-Valued Momenta, and Non-Commutative Fields}",
    doi = "10.1007/978-3-662-63097-6",
    isbn = "978-3-662-63095-2, 978-3-662-63097-6",
    series = "Lecture Notes in Physics",
    volume = "986",
    month = "6",
    year = "2021",
    publisher = "Springer"
}

@article{Amelino-Camelia:2008aez,
    author = "Amelino-Camelia, Giovanni",
    title = "{Quantum-Spacetime Phenomenology}",
    eprint = "0806.0339",
    archivePrefix = "arXiv",
    primaryClass = "gr-qc",
    doi = "10.12942/lrr-2013-5",
    journal = "Living Rev. Rel.",
    volume = "16",
    pages = "5",
    year = "2013"
}

@article{Arzano:2022nlo,
    author = "Arzano, Michele and D'Esposito, Vittorio and Gubitosi, Giulia",
    title = "{Fundamental decoherence from quantum spacetime}",
    eprint = "2208.14119",
    archivePrefix = "arXiv",
    primaryClass = "gr-qc",
    doi = "10.1038/s42005-023-01159-3",
    journal = "Commun. Phys.",
    volume = "6",
    number = "1",
    pages = "242",
    year = "2023"
}

@article{Lukierski:1992dt,
    author = "Lukierski, Jerzy and Nowicki, Anatol and Ruegg, Henri",
    title = "{New quantum Poincare algebra and k deformed field theory}",
    reportNumber = "UGVA-DPT-1992-07-776, LPTB-92-04",
    doi = "10.1016/0370-2693(92)90894-A",
    journal = "Phys. Lett. B",
    volume = "293",
    pages = "344--352",
    year = "1992"
}

@article{Majid:1994cy,
    author = "Majid, S. and Ruegg, H.",
    title = "{Bicrossproduct structure of kappa Poincare group and noncommutative geometry}",
    eprint = "hep-th/9405107",
    archivePrefix = "arXiv",
    reportNumber = "DAMTP-94-24, UGVA-DPT-1994-03-844",
    doi = "10.1016/0370-2693(94)90699-8",
    journal = "Phys. Lett. B",
    volume = "334",
    pages = "348--354",
    year = "1994"
}

@article{Arzano:2026gng,
    author = "Arzano, Michele and Del Prete, Antonio and Frattulillo, Domenico",
    title = "{Quantum Evolution of Hopf Algebra Hamiltonians}",
    eprint = "2602.07887",
    archivePrefix = "arXiv",
    primaryClass = "quant-ph",
    month = "2",
    year = "2026"
}

@article{Borowiec:2009vb,
    author = "Borowiec, A. and Pachol, A.",
    title = "{Classical basis for kappa-Poincare algebra and doubly special relativity theories}",
    eprint = "0903.5251",
    archivePrefix = "arXiv",
    primaryClass = "hep-th",
    doi = "10.1088/1751-8113/43/4/045203",
    journal = "J. Phys. A",
    volume = "43",
    pages = "045203",
    year = "2010"
}

@article{Akhmedov:2009rb,
    author = "Akhmedov, Evgeny Kh. and Smirnov, Alexei Yu.",
    title = "{Paradoxes of neutrino oscillations}",
    eprint = "0905.1903",
    archivePrefix = "arXiv",
    primaryClass = "hep-ph",
    doi = "10.1134/S1063778809080122",
    journal = "Phys. Atom. Nucl.",
    volume = "72",
    pages = "1363--1381",
    year = "2009"
}

@Inbook{Radics2026,
author="Radics, Balint",
title="Neutrino Flavour Oscillations",
bookTitle="Neutrino Physics: A Student's Guide to Simulation",
year="2026",
publisher="Springer Nature Switzerland",
address="Cham",
pages="147--193",
isbn="978-3-032-03993-4",
doi="10.1007/978-3-032-03993-4_6",
url="https://doi.org/10.1007/978-3-032-03993-4_6"
}

@article{IceCube:2018dnn,
    author = "Aartsen, M. G. and others",
    collaboration = "IceCube, Fermi-LAT, MAGIC, AGILE, ASAS-SN, HAWC, H.E.S.S., INTEGRAL, Kanata, Kiso, Kapteyn, Liverpool Telescope, Subaru, Swift NuSTAR, VERITAS, VLA/17B-403",
    title = "{Multimessenger observations of a flaring blazar coincident with high-energy neutrino IceCube-170922A}",
    eprint = "1807.08816",
    archivePrefix = "arXiv",
    primaryClass = "astro-ph.HE",
    doi = "10.1126/science.aat1378",
    journal = "Science",
    volume = "361",
    number = "6398",
    pages = "eaat1378",
    year = "2018"
}

@article{DEsposito:2023psn,
    author = "D'Esposito, Vittorio and Gubitosi, Giulia",
    title = "{Constraints on quantum spacetime-induced decoherence from neutrino oscillations}",
    eprint = "2306.14778",
    archivePrefix = "arXiv",
    primaryClass = "hep-ph",
    doi = "10.1103/PhysRevD.110.026004",
    journal = "Phys. Rev. D",
    volume = "110",
    number = "2",
    pages = "026004",
    year = "2024"
}

@misc{giunti2004theoryneutrinooscillations,
      title={Theory of Neutrino Oscillations}, 
      author={Carlo Giunti},
      year={2004},
      eprint={hep-ph/0311241},
      archivePrefix={arXiv},
      primaryClass={hep-ph},
      url={https://arxiv.org/abs/hep-ph/0311241}, 
}

@article{Giunti:2001kj,
    author = "Giunti, C.",
    title = "{Energy and momentum of oscillating neutrinos}",
    eprint = "hep-ph/0104148",
    archivePrefix = "arXiv",
    doi = "10.1142/S0217732301005801",
    journal = "Mod. Phys. Lett. A",
    volume = "16",
    pages = "2363",
    year = "2001"
}

@article{KamLAND:2008dgz,
    author = "Abe, S. and others",
    collaboration = "KamLAND",
    title = "{Precision Measurement of Neutrino Oscillation Parameters with KamLAND}",
    eprint = "0801.4589",
    archivePrefix = "arXiv",
    primaryClass = "hep-ex",
    doi = "10.1103/PhysRevLett.100.221803",
    journal = "Phys. Rev. Lett.",
    volume = "100",
    pages = "221803",
    year = "2008"
}

@article{Super-Kamiokande:2023jbt,
    author = "Abe, K. and others",
    collaboration = "Super-Kamiokande",
    title = "{Solar neutrino measurements using the full data period of Super-Kamiokande-IV}",
    eprint = "2312.12907",
    archivePrefix = "arXiv",
    primaryClass = "hep-ex",
    reportNumber = "FERMILAB-PUB-24-1045-PPD",
    doi = "10.1103/PhysRevD.109.092001",
    journal = "Phys. Rev. D",
    volume = "109",
    number = "9",
    pages = "092001",
    year = "2024"
}

@article{Bozza:2025wqo,
    author = "Bozza, Riccardo Maria and di Risi, Vigilante and Matteucci, Giuseppe and Oliviero, Veronica and Ricciardi, Giulia and Vissani, Francesco",
    title = "{The flux of electron antineutrinos from supernova SN1987A data}",
    eprint = "2501.09445",
    archivePrefix = "arXiv",
    primaryClass = "hep-ph",
    doi = "10.1088/1475-7516/2025/05/027",
    journal = "JCAP",
    volume = "05",
    pages = "027",
    year = "2025"
}

@article{IceCube:2018cha,
    author = "Aartsen, M. G. and others",
    collaboration = "IceCube",
    title = "{Neutrino emission from the direction of the blazar TXS 0506+056 prior to the IceCube-170922A alert}",
    eprint = "1807.08794",
    archivePrefix = "arXiv",
    primaryClass = "astro-ph.HE",
    doi = "10.1126/science.aat2890",
    journal = "Science",
    volume = "361",
    number = "6398",
    pages = "147--151",
    year = "2018"
}

@article{KamLAND:2010fvi,
    author = "Gando, A. and others",
    collaboration = "KamLAND",
    title = "{Constraints on $\theta_{13}$ from A Three-Flavor Oscillation Analysis of Reactor Antineutrinos at KamLAND}",
    eprint = "1009.4771",
    archivePrefix = "arXiv",
    primaryClass = "hep-ex",
    doi = "10.1103/PhysRevD.83.052002",
    journal = "Phys. Rev. D",
    volume = "83",
    pages = "052002",
    year = "2011"
}

@article{FermiGBMLAT:2009nfe,
    author = "Ackermann, M. and others",
    collaboration = "Fermi GBM/LAT",
    title = "{A limit on the variation of the speed of light arising from quantum gravity effects}",
    eprint = "0908.1832",
    archivePrefix = "arXiv",
    primaryClass = "astro-ph.HE",
    doi = "10.1038/nature08574",
    journal = "Nature",
    volume = "462",
    pages = "331--334",
    year = "2009"
}

@article{IceCube:2017qyp,
    author = "Aartsen, M. G. and others",
    collaboration = "IceCube",
    title = "{Neutrino Interferometry for High-Precision Tests of Lorentz Symmetry with IceCube}",
    eprint = "1709.03434",
    archivePrefix = "arXiv",
    primaryClass = "hep-ex",
    doi = "10.1038/s41567-018-0172-2",
    journal = "Nature Phys.",
    volume = "14",
    number = "9",
    pages = "961--966",
    year = "2018"
}

@article{Arzano:2020jro,
    author = "Arzano, Michele and Bevilacqua, Andrea and Kowalski-Glikman, Jerzy and Rosati, Giacomo and Unger, Josua",
    title = "{$\kappa$-deformed complex fields and discrete symmetries}",
    eprint = "2011.09188",
    archivePrefix = "arXiv",
    primaryClass = "hep-th",
    doi = "10.1103/PhysRevD.103.106015",
    journal = "Phys. Rev. D",
    volume = "103",
    number = "10",
    pages = "106015",
    year = "2021"
}

@article{CPLEAR:1995fsp,
    author = "Adler, R. and others",
    collaboration = "CPLEAR",
    title = "{Tests of CPT symmetry and quantum mechanics with experimental data from CPLEAR}",
    eprint = "hep-ex/9511001",
    archivePrefix = "arXiv",
    reportNumber = "CERN-PPE-95-149",
    doi = "10.1016/0370-2693(95)01416-0",
    journal = "Phys. Lett. B",
    volume = "364",
    pages = "239--245",
    year = "1995"
}

@article{Arzano:2014cya,
    author = "Arzano, Michele",
    title = "{Purity is not eternal in theories with Planck-scale deformed symmetries}",
    eprint = "1403.6457",
    archivePrefix = "arXiv",
    primaryClass = "hep-th",
    doi = "10.1103/PhysRevD.90.024016",
    journal = "Phys. Rev. D",
    volume = "90",
    number = "2",
    pages = "024016",
    year = "2014"
}

@article{LHCb:2016gsk,
    author = "Aaij, Roel and others",
    collaboration = "LHCb",
    title = "{A precise measurement of the $B^0$ meson oscillation frequency}",
    eprint = "1604.03475",
    archivePrefix = "arXiv",
    primaryClass = "hep-ex",
    reportNumber = "LHCB-PAPER-2015-031, CERN-EP-2016-084",
    doi = "10.1140/epjc/s10052-016-4250-2",
    journal = "Eur. Phys. J. C",
    volume = "76",
    number = "7",
    pages = "412",
    year = "2016"
}

@article{LHCb:2021ykz,
    author = "Aaij, Roel and others",
    collaboration = "LHCb",
    title = "{Observation of the Mass Difference Between Neutral Charm-Meson Eigenstates}",
    eprint = "2106.03744",
    archivePrefix = "arXiv",
    primaryClass = "hep-ex",
    reportNumber = "LHCb-PAPER-2021-009, CERN-EP-2021-099",
    doi = "10.1103/PhysRevLett.127.111801",
    journal = "Phys. Rev. Lett.",
    volume = "127",
    number = "11",
    pages = "111801",
    year = "2021"
}

@article{LHCb:2024hyb,
    author = "Aaij, Roel and others",
    collaboration = "LHCb",
    title = "{Measurement of D0-D{\textasciimacron}0 mixing and search for CP violation with D0{\textrightarrow}K+{\ensuremath{\pi}}- decays}",
    eprint = "2407.18001",
    archivePrefix = "arXiv",
    primaryClass = "hep-ex",
    reportNumber = "LHCb-PAPER-2024-008, CERN-EP-2024-178",
    doi = "10.1103/PhysRevD.111.012001",
    journal = "Phys. Rev. D",
    volume = "111",
    number = "1",
    pages = "012001",
    year = "2025"
}

@book{Giunti:2007ry,
    author = "Giunti, Carlo and Kim, Chung W.",
    title = "{Fundamentals of Neutrino Physics and Astrophysics}",
    doi = "10.1093/acprof:oso/9780198508717.001.0001",
    isbn = "978-0-19-850871-7",
    year = "2007"
}

@article{Kovacevic:2012an,
    author = "Kovacevic, D. and Meljanac, S. and Pachol, A. and Strajn, R.",
    title = "{Generalized Poincare algebras, Hopf algebras and kappa-Minkowski spacetime}",
    eprint = "1202.3305",
    archivePrefix = "arXiv",
    primaryClass = "hep-th",
    doi = "10.1016/j.physletb.2012.03.062",
    journal = "Phys. Lett. B",
    volume = "711",
    pages = "122--127",
    year = "2012"
}

@article{Ruegg:1994bk,
    author = "Ruegg, H. and Tolstoi, V. N.",
    title = "{Representation theory of quantized Poincare algebra: Tensor operators and their applications to one particle systems}",
    eprint = "hep-th/9406146",
    archivePrefix = "arXiv",
    reportNumber = "UGVA-DPT-1993-07-828",
    doi = "10.1007/BF00739419",
    journal = "Lett. Math. Phys.",
    volume = "32",
    pages = "85--102",
    year = "1994"
}

@article{Brustein:2001ik,
    author = "Brustein, Ram and Eichler, David and Foffa, Stefano",
    title = "{Probing the Planck scale with neutrino oscillations}",
    eprint = "hep-ph/0106309",
    archivePrefix = "arXiv",
    doi = "10.1103/PhysRevD.65.105006",
    journal = "Phys. Rev. D",
    volume = "65",
    pages = "105006",
    year = "2002"
}

@article{Kostelecky:2003cr,
    author = "Kostelecky, V. Alan and Mewes, Matthew",
    title = "{Lorentz and CPT violation in neutrinos}",
    eprint = "hep-ph/0309025",
    archivePrefix = "arXiv",
    reportNumber = "IUHET-459",
    doi = "10.1103/PhysRevD.69.016005",
    journal = "Phys. Rev. D",
    volume = "69",
    pages = "016005",
    year = "2004"
}

@article{Lisi:2000zt,
    author = "Lisi, E. and Marrone, A. and Montanino, D.",
    title = "{Probing possible decoherence effects in atmospheric neutrino oscillations}",
    eprint = "hep-ph/0002053",
    archivePrefix = "arXiv",
    doi = "10.1103/PhysRevLett.85.1166",
    journal = "Phys. Rev. Lett.",
    volume = "85",
    pages = "1166--1169",
    year = "2000"
}

@article{Amelino-Camelia:2000stu,
    author = "Amelino-Camelia, Giovanni",
    title = "{Relativity in space-times with short distance structure governed by an observer independent (Planckian) length scale}",
    eprint = "gr-qc/0012051",
    archivePrefix = "arXiv",
    doi = "10.1142/S0218271802001330",
    journal = "Int. J. Mod. Phys. D",
    volume = "11",
    pages = "35--60",
    year = "2002"
}

@article{Amelino-Camelia:2025lqn,
    author = "Amelino-Camelia, Giovanni and D'Amico, Giacomo and Fabiano, Giuseppe and Frattulillo, Domenico and Gubitosi, Giulia and Moia, Alessandro and Rosati, Giacomo",
    title = "{On testing in-vacuo dispersion with the most energetic neutrinos: KM3-230213A case study}",
    eprint = "2502.13093",
    archivePrefix = "arXiv",
    primaryClass = "astro-ph.HE",
    doi = "10.1016/j.physletb.2025.139764",
    journal = "Phys. Lett. B",
    volume = "868",
    pages = "139764",
    year = "2025"
}

@article{Christian:2004xb,
    author = "Christian, Joy",
    title = "{Testing quantum gravity via cosmogenic neutrino oscillations}",
    eprint = "gr-qc/0409077",
    archivePrefix = "arXiv",
    doi = "10.1103/PhysRevD.71.024012",
    journal = "Phys. Rev. D",
    volume = "71",
    pages = "024012",
    year = "2005"
}

@article{Sprenger:2010dg,
    author = "Sprenger, Martin and Bleicher, Marcus and Nicolini, Piero",
    title = "{Neutrino oscillations as a novel probe for a minimal length}",
    eprint = "1011.5225",
    archivePrefix = "arXiv",
    primaryClass = "hep-ph",
    doi = "10.1088/0264-9381/28/23/235019",
    journal = "Class. Quant. Grav.",
    volume = "28",
    pages = "235019",
    year = "2011"
}

\end{document}